\documentclass[aps, prd, preprint, superscriptaddress,nofootinbib,amsmath,amssymb
]{revtex4-1}

\usepackage{amsmath}
\usepackage{graphicx}% Include figure files
\usepackage{dcolumn}% Align table columns on decimal point
\usepackage{bm}% bold math
\usepackage{hyperref}% add hypertext capabilities
\usepackage{todonotes}
\usepackage[normalem]{ulem}

\makeatletter
\def\frontmatter@affiliationfont{\footnotesize}
\makeatother

\usepackage{cancel}

\newcommand{\fortepiano}{\texttt{FortEPiaNO}}
\newcommand{\parthenope}{\texttt{PArthENoPE}}
\newcommand{\Neff}{\ensuremath{N_{\rm eff}}}
\newcommand{\dmpd}{\ensuremath{\delta m_3^2}}

\begin{document}

%\preprint{APS/123-QED}

\title{Big Bang Nucleosynthesis Constraints on Pseudo-Dirac Neutrinos}

\author{Chee Sheng Fong}
	\email{sheng.fong@ufabc.edu.br}
    \affiliation{Centro de Ciências Naturais e Humanas,
Universidade Federal do ABC, 09.210-170, Santo André, SP, Brazil}
\author{Stefano Gariazzo}
	\email{gariazzo@ific.uv.es}
    \affiliation{University of Turin, Physics department and INFN, Sezione di Torino, Via P. Giuria 1, I–10125 Torino, Italy}
    \affiliation{Instituto de Física Corpuscular (IFIC), CSIC-Universitat de València, Spain}
\author{Jaume Moncho}
	\email{jaumon@ific.uv.es}
    \affiliation{Instituto de Física Corpuscular (IFIC), CSIC-Universitat de València, Spain}
	\author{Yago Porto}
	\email{yago.porto@tum.de}
\affiliation{Physik-Department, Technische Universit{\"a}t München, James-Franck-Stra{\ss}e, 85748 Garching, Germany} 


\begin{abstract}
The nature of neutrino mass is a major open problem and its discovery is crucial in guiding us towards the next Standard Model (SM) of particle physics. In this work, we focus on the possibility that neutrinos are \emph{pseudo-Dirac}, i.e.\ the SM neutrinos mix almost maximally with right-handed neutrinos to form pseudo-Dirac pairs, with new mass squared splitting not yet measured in experiments.
In the early Universe, this can lead to population of the right-handed neutrinos and depletion of the SM neutrinos. Big Bang Nucleosynthesis (BBN) can be affected mainly through the depletion of the electron neutrino number density and a change of cosmic expansion rate. We show that the former effect dominates in the low-splitting regime and, under the assumption of maximal mixing and one nonzero pseudo-Dirac (PD) mass splitting at a time, our direct numerical calculations indicate that mass splittings of the third pair of mass eigenstates $|\delta m_3^2|\gtrsim10^{-8} \,{\rm eV}^2$ are strongly disfavoured by primordial helium-4 ($^4$He) abundance measurements. In particular, for $|\delta m_3^2|=10^{-8} \,{\rm eV}^2$, the predicted $^4$He abundance differs from the PDG and LBT determinations by $2.8\sigma$ and $5.9\sigma$, respectively, while deuterium shows a discrepancy of only $0.76\sigma$, mainly due to its larger theoretical uncertainty.
Due to numerical challenges in carrying out the full calculation for smaller mass splitting, we extrapolate the electron neutrino phase space distribution under the assumption of flavor equilibration, obtaining an optimistic sensitivity of $|\delta m_3^2| \sim 3 \times 10^{-11}\,{\rm eV}^2$ from primordial $^4$He abundance measurements.
\end{abstract}

\maketitle

%\tableofcontents

\section{\label{sec:intro}Introduction}

The nature of the Standard Model (SM) neutrino mass is one of the
major open questions in particle physics. After the electroweak symmetry
breaking, the SM neutrinos, being the only electrically neutral
fermions in the SM, can have either Majorana mass or Dirac mass. The
former scenario includes a violation of the total lepton number $L$ by two units, while the
latter conserves $L$ but requires additional fermionic degrees of
freedom, the so-called right-handed or sterile neutrinos which do
not feel any SM gauge interactions. The direct evidence of the former
would be the observation of neutrinoless double beta ($0\nu\beta\beta$)
decay process~\cite{DellOro:2016tmg,Dolinski:2019nrj,Gomez-Cadenas:2023vca}, while a possible indirect evidence of the latter is through the observation of
additional relativistic degrees of freedom, $N_{{\rm eff}}$, in the
early universe due to light right-handed neutrinos~\cite{Chen:2015dka}. 

An interesting possibility, known as pseudo-Dirac or quasi-Dirac scenario~\cite{Valle:1982yw,Wolfenstein:1981kw, Anamiati:2017rxw, Anamiati:2019maf, Petcov:1982ya}\footnote{
Sometimes a distinction is made between pseudo-Dirac and quasi-Dirac neutrinos: the former referring to active--active pairs (a scenario which is already ruled out), and the latter to active--sterile pairs, as in the scenario considered here. In this work, we will use pseudo-Dirac neutrinos to refer to active-sterile pairs.},
is that neutrinos do have Majorana masses, but mix almost maximally with
the right-handed neutrinos to form pseudo-Dirac pairs with new yet-to-be-measured mass squared splittings $\delta m^{2}$ among them. 
Although pseudo-Dirac neutrinos have Majorana masses,
partial cancellation occurs in the pseudo-Dirac pair contributions
to the amplitude for $0\nu\beta\beta$ decay process, resulting in
unobservable rate in any foreseeable $0\nu\beta\beta$ decay experiment.
On the flip side, the additional right-handed neutrinos together
with new mass splitting bring in new opportunities in experimental
searches: new mass splittings can be searched through neutrino oscillation phenomena especially from far-away sources such as solar or astrophysical neutrinos, and the production of right-handed neutrinos in the early Universe.

For pseudo-Dirac neutrinos, the new mass splittings pertaining to the first two pairs of mass eigenstates have been derived using solar neutrino data $|\delta m_{1,2}^2| \lesssim 10^{-11}\,{\rm eV}^2$~\cite{Cirelli:2004cz,deGouvea:2009fp,Donini:2011jh,Anamiati:2017rxw,Ansarifard:2022kvy}, while a much weaker constraint has been obtained for the one related to the third pair of mass eigenstates, $|\delta m_{3}^2| \lesssim 10^{-5}\,{\rm eV}^2$~\cite{Anamiati:2017rxw} and a recent study shows that future DUNE-like experiments cannot improve $|\delta m_{3}^2|$ bound much further~\cite{Bitter:2026vmi}.
Utilizing astrophysical neutrinos, exclusion windows of much smaller mass splittings $|\delta m^2| \ll 10^{-12}\,{\rm eV}^2$ have been obtained~\cite{Keranen:2003xd,Beacom:2003eu,Cirelli:2004cz,Esmaili:2009fk,Esmaili:2012ac,Joshipura:2013yba,Brdar:2018tce,DeGouvea:2020ang,Martinez-Soler:2021unz,Rink:2022nvw,Carloni:2022cqz,Fong:2024msb,Dev:2024yrg,Carloni:2025dhv}. Using $N_{{\rm eff}}$ measurements in the cosmic microwave background
(CMB)~\cite{Cirelli:2004cz,Fong:2025xhh}, ref.~\cite{Fong:2025xhh} obtained  $|\delta m_3^2| \lesssim 2\times 10^{-6}\,{\rm eV}^2$ from the current CMB measurements and showed that future CMB can improve this bound by an order of magnitude.
In this work, we will focus on the constraint from Big Bang Nucleosynthesis
(BBN), which is sensitive to the change in electron neutrino number density as well as to $N_{\rm eff}$, which affects the cosmic expansion rate~\cite{Barbieri:1989ti,Enqvist:1990ek,Kirilova:1997sv,Kirilova:1999xj,Dolgov:2003sg,Cirelli:2004cz,Kirilova:2006wh}.
We use the state-of-the-art code \texttt{FortEPiaNO}~\cite{Gariazzo:2019gyi,Bennett:2020zkv} to study the evolution of neutrino phase space distributions, which is then fed into \parthenope~\cite{Consiglio:2017pot,Pisanti:2007hk,Gariazzo:2021iiu} to compute the light element abundances from BBN.
Using such results together with available measurements of light element abundances, we show that stronger constraints by several orders of magnitude can be obtained in comparison to those derived using $N_{\rm eff}$ alone~\cite{Fong:2025xhh}.

This work is organized as follows. We begin by reviewing the scenario of pseudo-Dirac neutrinos in the early Universe in Section~\ref{sec:model}, followed by a discussion of their effect on neutrino decoupling in Section~\ref{sec:nu_decoupling}. 
In Section~\ref{sec:bbn}, we investigate in detail how their effect on BBN depends on pseudo-Dirac mass splittings and in Section~\ref{sec:results}, we present our constraints and most optimistic sensitivities. Finally, we summarize our findings in Section~\ref{sec:conclusions}. 
In Appendix~\ref{app:CP-asymmetry}, we discuss the potential relevance of CP-asymmetry contribution to the matter potential.

\section{\label{sec:model}Pseudo-Dirac neutrinos}

After the electroweak symmetry breaking, one can write down both Majorana
and Dirac mass terms for the SM neutrinos; the latter requires the
introduction of right-handed neutrinos. 
Let us consider
a simplified model with a SM neutrino $\nu_{{\rm SM}}$ and a right-handed
neutrino $\nu_{R}$.
One can write down a mass term $\overline{\nu^{c}}M\nu$
with $\nu=\left(\nu_{{\rm SM}}^{c},\nu_{R}\right)^{T}$ where 
\begin{eqnarray}
{\cal M} & = & \left(\begin{array}{cc}
m_{M} & m_{D}\\
m_{D} & m'_{M}
\end{array}\right).
\end{eqnarray}
In principle, there is only one physical phase in ${\cal M}$. Nevertheless,
for illustration purposes, we will choose a real $m_{D}>0$ while keeping
both $m_{M}$ and $m'_{M}$ complex. For Dirac neutrinos, we have
$m_{M}=m'_{M}=0$ and $L$ is conserved. For Majorana neutrinos, we
have that $m_{M}$ and/or $m'_{M}$ are nonzero and $L$ is violated. The
pseudo-Dirac neutrinos are defined by the condition $\left|m_{M}\right|,\left|m'_{M}\right|\ll m_{D}$.
One can diagonalize the symmetric matrix by a unitary matrix
\begin{eqnarray}
U & = & \left(\begin{array}{cc}
\cos\theta & e^{-i\phi}\sin\theta\\
-e^{i\phi}\sin\theta & \cos\theta
\end{array}\right)\left(\begin{array}{cc}
e^{i\chi} & 0\\
0 & e^{i\xi}
\end{array}\right),
\end{eqnarray}
 such that $U^{\dagger}MU^{*}={\rm diag}\left(m_{-},m_{+}\right)$
and the resulting quasi-degenerate mass squared eigenvalues are
\begin{eqnarray}
m_{\mp}^{2} & \simeq & m_{D}^{2}\mp\frac{\delta m^{2}}{2},
\end{eqnarray}
where $\delta m^{2}\equiv2m_{D}\left|m_{M}^{*}+m'_{M}\right|$, while
the mixing angle and the phases are given by
\begin{eqnarray}
\tan2\theta & = & \frac{2\left|m_{M}^{*}+m'_{M}\right|m_{D}}{\left|m'_{M}\right|^{2}-\left|m_{M}\right|^{2}},\\
e^{i\phi} & = & \frac{m_{M}^{*}+m'_{M}}{\left|m_{M}^{*}+m'_{M}\right|},\\
\chi & = & \frac{1}{2}\arg\left[-m_{M}\left(m_{-}^{2}-\left|m'_{M}\right|^{2}\right)-m'{}_{M}^{*}m_{D}^{2}\right],\\
\xi & = & \frac{1}{2}\arg\left[m'_{M}\left(m_{+}^{2}-\left|m_{M}\right|^{2}\right)+m{}_{M}^{*}m_{D}^{2}\right].
\end{eqnarray}
Here, $\chi$ and $\xi$ are Majorana phases, which affect $0\nu\beta\beta$
decay process but do not affect neutrino oscillations. Maximal mixing
$\theta=\pi/4$ is obtained when $\left|m'_{M}\right|=\left|m_{M}\right|$.
For $\left|m'_{M}\right|\sim\left|m_{M}\right|$ and $|m_M|,|m'_M|\ll m_D$, a deviation from
maximal mixing $\delta\theta\equiv\pi/4-\theta$ can be written as
\begin{eqnarray}
\delta\theta & \simeq & \frac{\left|m'_{M}\right|^{2}-\left|m_{M}\right|^{2}}{4\left|m_{M}^{*}+m'_{M}\right|m_{D}}=\frac{\left|m'_{M}\right|^{2}-\left|m_{M}\right|^{2}}{8\left|m_{M}^{*}+m'_{M}\right|^{2}}\frac{\delta m^{2}}{m_{D}^{2}}
\implies |\delta \theta|
\lesssim\frac{\left|\delta m^{2}\right|}{8m_{D}^{2}},\label{eq:deviation_maximal_mixing}
\end{eqnarray}
where we have assumed no accidental cancellation between $m_M$ and $m'_M$ either in the numerator or denominator, which can lead to very small or very large deviation from maximal mixing.
In other words, the natural expectation is that the deviation from maximal mixing is given by the relation above, i.e.\ expected to be much smaller than one.

\subsection{\label{sec:matter}Matter effect and resonant transition}

In the simplified model, we can write the Hamiltonian including the
SM matter potential $V={\rm diag}\left(a,0\right)$ as\footnote{We have subtracted $\left(m_{D}^{2}+\frac{1}{2}\delta m^{2}\cos2\theta\right)I_{2\times2}$
which does not affect neutrino oscillation.} 
\begin{eqnarray}
{\cal H} & = & \frac{1}{2E}U\hat{m}^{2}U^{\dagger}+V=\frac{\delta m^{2}}{4E}\left(\begin{array}{cc}
-2\cos2\theta & e^{-i\phi}\sin2\theta\\
e^{i\phi}\sin2\theta & 0
\end{array}\right)+\left(\begin{array}{cc}
a & 0\\
0 & 0
\end{array}\right),\label{eq:Hamiltonian}
\end{eqnarray}
where $\hat{m}^{2}={\rm diag}\left(m_{-}^{2},m_{+}^{2}\right)$.
For temperatures below the muon mass, assuming thermal equilibrium for electron, positron, neutrino and antineutrino number densities, we have \cite{Notzold:1987ik}
\begin{eqnarray}
a & = & -\frac{1}{\alpha}c_{2}G_{F}^{2}T^{4}E,\label{eq:matter_potential}
\end{eqnarray}
with
\begin{eqnarray}
c_{2} & = & \frac{14}{45}\pi\left(3-\sin^{2}\theta_{W}\right)\sin^{2}\theta_{W},
\end{eqnarray}
where $\alpha\simeq1/137$, $G_{F}=1.166\times10^{-5}\,{\rm GeV}^{-2}$,
and $\sin^{2}\theta_{W}=0.23$.
In this work, we will neglect CP-asymmetry contribution to the matter potential which is subdominant for $T \gtrsim 0.8$ MeV (see discussion in Appendix~\ref{app:CP-asymmetry}).

The matter resonant condition is obtained when the diagonal terms in eq.~\eqref{eq:Hamiltonian} are equal in magnitude which translates to
\begin{eqnarray}
\frac{\delta m^{2}}{2E}\cos2\theta & = & -\frac{1}{\alpha}c_{2}G_{F}^{2}T^{4}E,
\end{eqnarray}
which shows that the resonance can only happen for $\delta m^{2}<0$ in the convention that $\cos 2\theta$ is non-negative or $\theta \leq \pi/4$.
Using eq. (\ref{eq:deviation_maximal_mixing}), we obtain
\begin{eqnarray}
\frac{1}{\alpha}c_{2}G_{F}^{2}T^{4}E & \lesssim & \frac{\left|\delta m^{2}\right|^{2}}{8Em_{D}^{2}}\nonumber \\
\implies\left|\delta m^{2}\right| & \gtrsim & \sqrt{\frac{8}{\alpha}c_{2}}G_{F}T^{2}Em_{D}=4.8\times10^{-5}\,{\rm eV}^{2}\left(\frac{m_{D}}{0.05\,{\rm eV}}\right)\left(\frac{T}{1\,{\rm MeV}}\right)^{3}.
\end{eqnarray}
This tells us that the resonant condition can only happen for large mass splittings, which
are already ruled out experimentally. 
Furthermore, as we will discuss in the next section, for pseudo-Dirac neutrinos with almost maximal mixing, the resonant condition does not play a practical role because it can only occur when matter effects become subdominant while the vacuum active-sterile mixing is in any case almost maximal. From here, we can also conclude that the sign of $\delta m^2$ does not play a role, a fact which we will confirm numerically later.

\subsection{Effective 3+1 Hamiltonian}

For a realistic scenario of three SM neutrinos, one would need to
introduce two or three right-handed neutrinos to form two or three
pseudo-Dirac pairs. In this case, the mass matrix becomes either $5\times5$
or $6\times6$. Focusing on the scenario with three pseudo-Dirac pairs
$(j,j+3)$, with $j=1,2,3$, we will denote their mass squared splitting
as
\begin{eqnarray}
{\cal M}_{j,j+3}^{2} & = & m_{j}^{2}\mp\frac{1}{2}\delta m_{j}^{2}.
\end{eqnarray}
Even in this case, barring fine-tuned scenarios, the mixing between the SM neutrinos and right-handed
neutrinos is expected to be close to maximal as illustrated in eq.~\eqref{eq:deviation_maximal_mixing} and the first evidence of
pseudo-Dirac nature of neutrinos should come from the pseudo-Dirac
mass splitting. 
Therefore, in the rest of the work, we will only consider the maximal mixing scenario.

Assuming maximal mixing and one nonzero $\delta m_{i}^{2}$
at a time, one obtains an effective $4\times4$ free Hamiltonian in
the neutrino flavor basis \cite{Fong:2025xhh}
\begin{eqnarray}
{\cal H}_{0,j}^{{\rm eff}} & \equiv & \frac{1}{2E}\left(\begin{array}{cc}
U\hat{m}^{2}U^{\dagger} & \epsilon_{j}\\
\epsilon_{j}^{\dagger} & m_{j}^{2}
\end{array}\right),\label{eq:PD-hamiltonian}
\end{eqnarray}
where $U$ is the Pontecorvo--Maki--Nakagawa--Sakata (PMNS) matrix,
$\hat{m}^{2}={\rm diag}\left(m_{1}^{2},m_{2}^{2},m_{3}^{2}\right)$
and $\epsilon_{j}\equiv-\frac{1}{2}\delta m_{j}^{2}\left(U_{e j},U_{\mu j},U_{\tau j}\right)^{T}$.

\section{\label{sec:nu_decoupling}Neutrino decoupling in presence of pseudo-Dirac states}

\subsection{Neutrino decoupling}

Neutrino decoupling takes place around the MeV epoch, during the same period in which $e^+e^-$ annihilation heats the electromagnetic plasma. This entropy release changes the relation between the photon and neutrino temperatures, while residual weak interactions during decoupling induce small distortions in the active-neutrino momentum distributions. The same epoch also overlaps with the freeze-out of the weak processes that determine the neutron-to-proton ratio, whose rates depend explicitly on the $\nu_e$ and $\bar\nu_e$ spectra as well as on the expansion rate. A BBN calculation in the presence of new neutrino-sector dynamics must therefore keep track of both the momentum-dependent neutrino spectra and the background thermal evolution.

We describe the neutrino ensemble by density matrices $\varrho(t,p)$ and $\bar\varrho(t,p)$, for neutrinos and antineutrinos respectively
\footnote{We recall that the diagonal elements of the density matrix contain the momentum distribution function of the different neutrino flavor states, while off-diagonal elements describe the coherency of the neutrino system.}.
In physical variables, their evolution is governed by the quantum kinetic equation
\begin{equation}
\left(\partial_t-Hp\,\partial_p\right)\varrho(t,p)
=
-i\left[
{\cal H}_{0,j}^{\rm eff}(p)
+
V_{\rm M}(t,p),
\varrho(t,p)
\right]
+
{\cal C}[\varrho(t,p),\bar\varrho(t,p)],
\label{eq:qke_physical}
\end{equation}
with an analogous equation for $\bar\varrho(t,p)$. Here ${\cal H}_{0,j}^{\rm eff}(p)$ is the free pseudo-Dirac Hamiltonian defined in Eq.~\eqref{eq:PD-hamiltonian}, with $E\simeq p$ for relativistic neutrinos. 
The generalization of finite-temperature matter potential of Eq.~\eqref{eq:matter_potential} to take into account nonequilibrium neutrino energy density is
\begin{equation}
V_{\rm M}(t,p)
=
-\frac{8\sqrt{2}\,G_F p}{3}
\left(
\frac{\mathcal E_\ell}{m_W^2}
+
\frac{\mathcal E_\nu}{m_Z^2}
\right),
\label{eq:qke_matter_potential}
\end{equation}
where
\begin{equation}
\mathcal E_\ell
=
{\rm diag}(\rho_e,\rho_\mu,0,0),
\qquad
\mathcal E_\nu
=
S_a
\left[
\frac{1}{2\pi^2}
\int_0^\infty dp\,p^3\left(\varrho+\bar\varrho\right)
\right]
S_a,
\qquad
S_a={\rm diag}(1,1,1,0).
\label{eq:qke_energy_matrices}
\end{equation}
The $\mathcal E_\ell$ term in Eq.~\eqref{eq:qke_matter_potential} gives the flavor-space finite-temperature potential generated by the charged leptons in the plasma.
The matrix $\mathcal E_\nu$ gives the active-neutrino background contribution to the forward-scattering potential, with the projector $S_a$ restricting this contribution to the active sector. The collision operator ${\cal C}[\varrho,\bar\varrho]$ collects the weak $2\leftrightarrow2$ processes acting on the active sector, including $\nu e^\pm$ scattering and $e^+e^-\leftrightarrow\nu\bar\nu$~\cite{Sigl:1993ctk,Gariazzo:2019gyi}. 
Its sterile entries vanish, see for example~\cite{Gariazzo:2019gyi}.

The background thermal evolution is obtained from energy conservation,
\begin{equation}
\frac{d\rho_{\rm tot}}{dt}
+
3H\left(\rho_{\rm tot}+P_{\rm tot}\right)
=
0,
\label{eq:energy_conservation_decoupling}
\end{equation}
together with the Friedmann equation, $H^2=8\pi \rho_{\rm tot}/(3 M_{\rm Pl}^2)$ with $M_{\rm Pl}=1.22\times 10^{19}$ GeV. Here $\rho_{\rm tot}$ and $P_{\rm tot}$ include the electromagnetic plasma and the neutrino sector, plus thermal correction contributions from finite-temperature Quantum Electrodynamics (FTQED). The electromagnetic contribution is determined by the photon temperature, with $\rho_\gamma=\pi^2T_\gamma^4/15$ for photons, while the $e^\pm$ contribution is obtained from the corresponding finite-mass Fermi--Dirac integrals. Eq.~\eqref{eq:energy_conservation_decoupling} then determines the evolution of $T_\gamma$, while the neutrino contribution to $\rho_{\rm tot}$ and $P_{\rm tot}$ is computed from the momentum-dependent density matrices.

The $\nu_e$ and $\bar\nu_e$ spectra are particularly relevant because they enter directly in the charged-current reactions that convert protons to neutrons, see section~\ref{sec:bbn}.
These rates determine the neutron abundance before the onset of nuclear burning. Since most surviving neutrons are subsequently incorporated into helium-4 (${}^4{\rm He}$), distortions of $\varrho_{ee}(t,p)$ and $\bar\varrho_{ee}(t,p)$ during the MeV epoch can directly modify the primordial ${}^4{\rm He}$ mass fraction
$Y_p \equiv 4n_{^4\text{He}}/n_B$ where $n_{^4\text{He}}$ and $n_B$ are the $^4$He and baryon number densities, respectively.
The expansion rate provides a second handle on the abundances: a larger radiation density shifts weak freeze-out, affecting the neutron abundance that controls $Y_p$, and changes the time available for deuterium burning. We now discuss how pseudo-Dirac oscillations modify precisely these ingredients during neutrino decoupling.

%%%%%%%%%%%%%%%%%%%%%%%%%%%%%%%%%%%%%%%%%%%%%%%%
\subsection{Pseudo-Dirac effects during decoupling}

In the pseudo-Dirac scenario, the small splitting $\delta m_j^2$ of the pair $(j,j+3)$ introduces an additional active--sterile oscillation frequency,
\begin{equation}
\omega_j
\simeq
\frac{|\delta m_j^2|}{2E}.
\label{eq:pd_frequency}
\end{equation}
The efficiency of active--sterile conversion is controlled by the competition between this frequency, the Hubble rate, the matter potential, and collisional damping. The first comparison fixes the cosmological time scale on which oscillations can become relevant. The Hubble rate sets the expansion time, $t_H\sim H^{-1}$, while $\omega_j^{-1}$ is the oscillation time. The phase accumulated over one Hubble time is therefore
\begin{equation}
\Delta\phi_H
\sim
\omega_j H^{-1}
=
\frac{\omega_j}{H}.
\label{eq:hubble_phase}
\end{equation}
If $\omega_j\ll H$, the Universe cools before a sizeable pseudo-Dirac phase can accumulate; if $\omega_j\gtrsim H$, oscillations can develop on cosmological time scales. This is only the first requirement for efficient conversion, since the in-medium mixing can still be suppressed by the matter potential and the coherence can still be damped by collisions.

A useful estimate of the temperature at which the pseudo-Dirac phase becomes cosmologically relevant is obtained by setting $\omega_j\sim H$. Taking a representative thermal energy $E\simeq \langle E\rangle\simeq 3.15T$ and using $H\simeq1.66\,g_*^{1/2}T^2/M_{\rm Pl}$ during radiation domination, one finds
\begin{equation}
T_H
\sim
\left(
\frac{|\delta m_j^2|M_{\rm Pl}}
{10.5\,g_*^{1/2}}
\right)^{1/3}.
\label{eq:tH_scaling}
\end{equation}
Taking the standard MeV-era value $g_*\simeq10.75$, appropriate for photons, $e^\pm$, and three active neutrino species before sizable departures from thermal equilibrium, this gives $T_H\simeq0.71\,{\rm MeV}$ for $|\delta m_j^2|=10^{-9}\,{\rm eV}^2$, $T_H\simeq1.5\,{\rm MeV}$ for $|\delta m_j^2|=10^{-8}\,{\rm eV}^2$, and $T_H\simeq3.3\,{\rm MeV}$ for $|\delta m_j^2|=10^{-7}\,{\rm eV}^2$.

The matter potential controls the in-medium mixing. For a two-level active--sterile system, the effective mixing angle is schematically
\begin{equation}
\sin^2 2\theta_m
\simeq
\frac{\omega_j^2\sin^2 2\theta}
{(\omega_j\cos 2\theta - V_{\rm M})^2+\omega_j^2\sin^2 2\theta}.
\label{eq:matter_mixing_angle}
\end{equation}
This expression makes clear that the resonance condition does not play a practical role in the pseudo-Dirac limit. Even if the formal cancellation $\omega_j\cos 2\theta = V_{\rm M}$ occurs, it does so at $|V_{\rm M}| = |\omega_j\cos 2\theta| \ll |\omega_j\sin 2\theta|$, since $\theta \simeq \pi/4$. Thus, by the time the resonance condition is satisfied, matter suppression has already become negligible,
dominated by vacuum mixing which is nearly maximal.
This remains true also for large splittings, e.g.\ $|\delta m^2| \gtrsim 10^{-5}\,\mathrm{eV}^2$, provided the system remains in the pseudo-Dirac limit. For $\theta \simeq \pi/4$, Eq.~\eqref{eq:matter_mixing_angle} reduces to
\begin{equation}
\sin^2 2\theta_m
\simeq
\frac{\omega_j^2}{V_{\rm M}^2+\omega_j^2}.
\label{eq:matter_mixing_angle_pd}
\end{equation}
Eq.~\eqref{eq:matter_mixing_angle_pd} shows that matter suppression is strong when $|V_{\rm M}| \gg \omega_j$ and is lifted when $\omega_j \gtrsim |V_{\rm M}|$. To estimate the corresponding temperature, we approximate the relevant size of the matter potential by Eq.~\eqref{eq:matter_potential}. As stated in Section~\ref{sec:matter}, we neglect the CP-asymmetric contribution, which may become comparable below $T\sim0.8$~MeV (Appendix~\ref{app:CP-asymmetry}),
\begin{equation}
|V_{\rm M}|
\simeq
%|a_{\rm FT}|
%\simeq
\frac{1}{\alpha}c_2G_F^2T^4E .
\label{eq:aFT_estimate}
\end{equation}
Taking $E\simeq3.15T$, the condition $\omega_j\sim |V_{\rm M}|$ gives
\begin{equation}
T_{\rm M}
\sim
\left[
\frac{\alpha |\delta m_j^2|}
{2c_2G_F^2(3.15)^2}
\right]^{1/6}.
\label{eq:tM_scaling}
\end{equation}
Numerically, this gives $T_{\rm M}\simeq0.40\,{\rm MeV}$ for $|\delta m_j^2|=10^{-9}\,{\rm eV}^2$, $T_{\rm M}\simeq0.59\,{\rm MeV}$ for $|\delta m_j^2|=10^{-8}\,{\rm eV}^2$, and $T_{\rm M}\simeq0.87\,{\rm MeV}$ for $|\delta m_j^2|=10^{-7}\,{\rm eV}^2$. Thus, for the splittings relevant to the BBN analysis, finite-temperature matter suppression can remain important down to temperatures around the MeV epoch, and can delay efficient conversion even after the pseudo-Dirac phase has begun to accumulate on cosmological time scales.

Collisions provide a third scale. Parametrically, the thermally averaged active weak collision rate behaves as
\begin{equation}
\Gamma_{\rm coll}\sim G_F^2T^5 .
\label{eq:gamma_coll}
\end{equation}
Comparing this rate with the representative pseudo-Dirac frequency ($\omega_j \sim \Gamma_{\rm coll}$), evaluated at $E\simeq3.15T$, gives
\begin{equation}
T_{\rm coll}
\sim
\left[
\frac{|\delta m_j^2|}
{2(3.15)G_F^2}
\right]^{1/6}.
\label{eq:tcoll_scaling}
\end{equation}
For this order-of-magnitude estimate, one obtains $T_{\rm coll}\simeq1.0\,{\rm MeV}$ for $|\delta m_j^2|=10^{-9}\,{\rm eV}^2$, $T_{\rm coll}\simeq1.5\,{\rm MeV}$ for $|\delta m_j^2|=10^{-8}\,{\rm eV}^2$, and $T_{\rm coll}\simeq2.2\,{\rm MeV}$ for $|\delta m_j^2|=10^{-7}\,{\rm eV}^2$. The numerical values should be understood as indicative, since the full collision operator carries process-dependent coefficients and momentum dependence.

The characteristic temperatures estimated above provide useful indications of when active--sterile oscillations may become relevant. However, they do not represent exact thresholds for efficient conversion, which depends on the combined effects of oscillations, matter suppression, and collisions. In particular, appreciable sterile production may occur even before matter suppression has been completely lifted.
For example, for $|\delta m_j^2|\sim 10^{-8}\,{\rm eV}^2$, the Hubble and collisional estimates point to $T\sim 1.5\,{\rm MeV}$, while the finite-temperature matter suppression is lifted only around $T_{\rm M}\sim 0.6\,{\rm MeV}$. In this estimate, matter suppression is therefore the last condition to become ineffective.

A complementary estimate of the onset of active--sterile conversion can be obtained by considering the effective sterile production rate. In the collisional regime, this can be estimated as
\begin{equation}
    \Gamma_s\sim \Gamma_{\rm coll}\sin^2 2\theta_m.
\end{equation}
In the matter suppressed regime, where $|V_M|\gg\omega_j$, using Eqs. \eqref{eq:pd_frequency}, \eqref{eq:matter_mixing_angle_pd}, \eqref{eq:aFT_estimate}, and \eqref{eq:gamma_coll}, we obtain 
\begin{equation}
    \Gamma_s\sim\Gamma_{\rm coll}\left(\frac{\omega_j}{V_M}\right)^2\sim\frac{\alpha^2|\delta m_j^2|^2}{4c_2^2(3.15)^4G_F^2T^7},
\end{equation}
where we have taken $E\simeq3.15T$. Requiring appreciable sterile production within a Hubble time, $\Gamma_s\sim H$, we get
\begin{equation}
    T_{\rm conv}\sim\left[\frac{\alpha^2|\delta m_j^2|^2M_{\rm Pl}}{4(3.15)^4c_2^2G_F^2(1.66g_*^{1/2})}\right]^{1/9}\propto |\delta m_j^2|^{2/9}.
    \label{eq:T_conv}
\end{equation}
For representative values of the mass splitting, we obtain $T_{\rm conv}\simeq 0.26{\rm \ MeV}$ for $|\delta m_j^2|=10^{-9}{\rm \ eV}^2$, $T_{\rm conv}\simeq 0.44{\rm \ MeV}$ for $|\delta m_j^2|=10^{-8}{\rm \ eV}^2$, and $T_{\rm conv}\simeq 0.73{\rm \ MeV}$ for $|\delta m_j^2|=10^{-7}{\rm \ eV}^2$.
Interestingly, this scaling is close to the numerical dependence of the fitted transition point $x_c$ shown in the  upper panel of Fig. \ref{fig:xc_a_dx_fits}, approximately $x_c\sim1/T_{\rm conv}\propto|\delta m_j^2|^{-2/9}$. The estimated conversion temperatures are also of the same order as the corresponding values of $T_M$. However, since the condition $|V_M|\gg\omega_j$ is not strictly satisfied at these temperatures, this agreement should be regarded as a suggestive parametric estimate rather than a self-consistent derivation of the observed scaling. The precise transition is determined by the full quantum kinetic evolution.

For sufficiently large $|\delta m_j^2|$, conversion overlaps with the epoch in which the active sector is still partially coupled to the electromagnetic plasma: collisions repopulate active states while oscillations transfer part of the population into sterile states, effectively opening the channel
\begin{equation}
e^\pm \rightarrow \nu_a \rightarrow \nu_s .
\end{equation}
This changes both the active-neutrino spectra and the photon--neutrino thermal history. For intermediate splittings, conversion occurs closer to weak freeze-out and mainly affects BBN through distortions of the $\nu_e$ and $\bar\nu_e$ spectra entering the $n\leftrightarrow p$ rates, together with the change in the expansion rate induced by the sterile population. For sufficiently small $|\delta m_j^2|$, conversion is delayed until after the BBN-relevant epoch, and the photon--neutrino thermal history remains essentially standard.

\begin{figure}
\centering
\includegraphics[width=0.9\columnwidth]{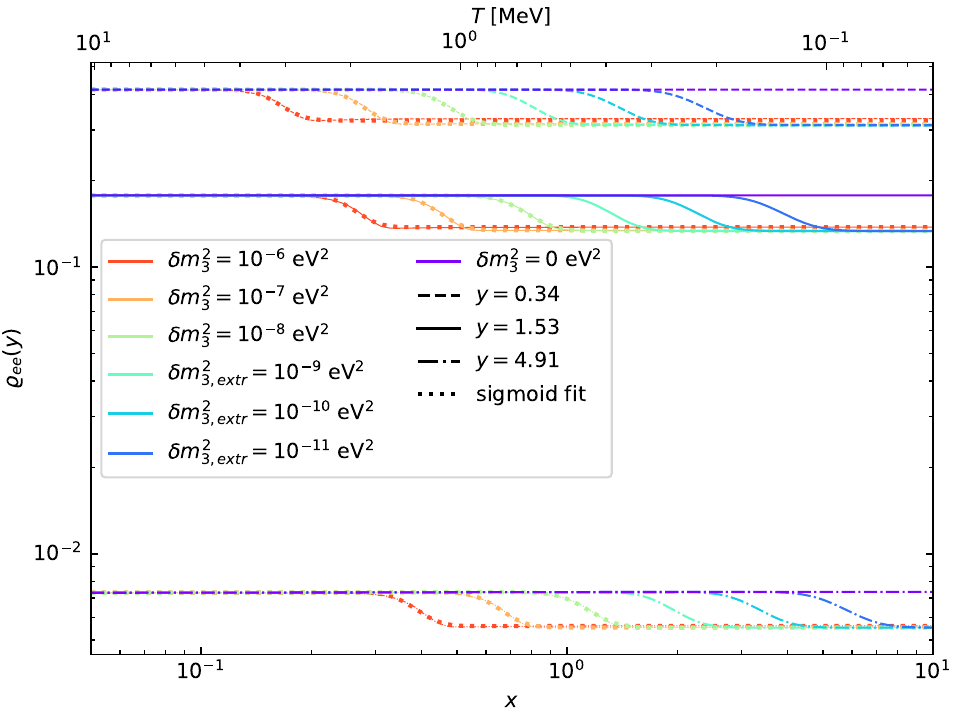}
\caption{\label{fig:rhoee}Evolution of the electron neutrino momentum distribution function for different values of the mass splitting \dmpd\ and comoving momenta $y$. Dotted lines represent the fit obtained by adopting Eq.~\eqref{eq:rhoee_sigmoid}, see section~\ref{sec:extrapolation} for details.}
\end{figure}

The conversion is momentum dependent because $\omega_j\propto E^{-1}$.
Different momentum modes therefore enter the conversion regime at different times,
producing a nonthermal distortion rather than a simple rescaling of a Fermi--Dirac
spectrum. This behavior is shown in Fig.~\ref{fig:rhoee} in terms of the comoving
evolution variable $x\equiv m_e a$ and the comoving momentum $y\equiv ap$, where $a$ is the scale factor, which is set to $a=1/T_\gamma$ initially. For
each fixed $y$, the electron-neutrino distribution $\varrho_{ee}(x,y)$ exhibits a
step-like depletion, with larger $|\dmpd|$ shifting the depletion to earlier times.
These momentum-dependent profiles are the \fortepiano\ output used in the BBN
calculation. Since direct runs become numerically impractical for sufficiently small
splittings, the next subsection describes how the observed oscillation pattern is
fitted and extrapolated to the late-conversion regime.

\begin{figure}
\centering
\includegraphics[width=0.7\columnwidth]{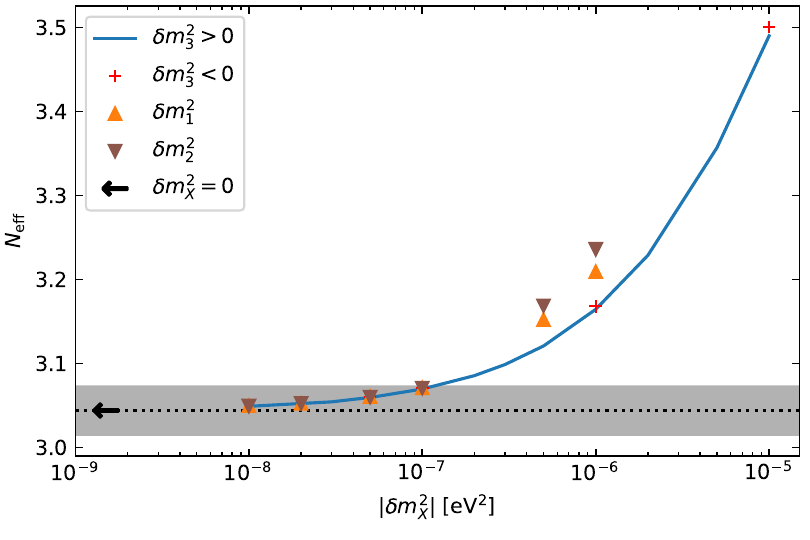}
\caption{\label{fig:Neff}Value of \Neff\ as a function of the pseudo-Dirac mass splitting.
The horizontal gray band represents a future optimistic $1\sigma=0.03$ bound on \Neff~\cite{CMB-S4:2016ple}.
The triangular markers show results obtained by switching on $\delta m_1^2$ or $\delta m_2^2$ individually. The points with $\delta m_3^2<0$ verify that the result is effectively insensitive to the sign of the splitting.
}
\end{figure}

Finally, in Fig.~\ref{fig:Neff} we report all the values of \Neff\ obtained by the \fortepiano\ runs, for different combinations of the mass splittings. This figure reports the results of \cite{Fong:2025xhh} and clearly depicts that \Neff\ converges to the standard value for small mass splittings.
As we discussed in the previous paragraph, however, even a standard value for \Neff\ may imply a significant depletion of electron neutrinos, which may have a significant impact on the BBN history.
We will discuss this point in further detail in the following section.

The impact on BBN depends on when conversion occurs relative to neutrino decoupling. The latter is controlled by the same weak processes entering the collision term ${\cal C}$, but with the condition $\Gamma_{\rm coll}\sim H$ rather than $\Gamma_{\rm coll}\sim\omega_j$. Using $\Gamma_{\rm coll}\sim G_F^2T^5$ and $H\simeq1.66\,g_*^{1/2}T^2/M_{\rm Pl}$ gives
\begin{equation}
T_{\rm dec}
\sim
\left(
\frac{1.66\,g_*^{1/2}}
{G_F^2M_{\rm Pl}}
\right)^{1/3},
\label{eq:tdec_estimate}
\end{equation}
which is of order MeV for the weak rates relevant to neutrino decoupling.
Even after neutrino decoupling, the scattering among neutrinos described by the collision term will still play a crucial role in equilibrating active and sterile neutrinos during the conversion.
Numerically, we have verified that switching off the collision term significantly reduces the depletion of the electron-neutrino number density. This is expected since, in the collisionless limit, the direct contribution of the third pseudo-Dirac pair to electron-neutrino depletion is suppressed by the small mixing element $\left|U_{e3}\right|^2$. 
With collisions included, we have verified that down to $|\delta m_3^2| \sim 10^{-8} \,{\rm eV}^2$, the final number densities are equilibrated $n_{\nu_e} \simeq n_{\nu_\mu} \simeq n_{\nu_\tau} \simeq n_{\nu_s}$.
Since direct \fortepiano\ calculations become numerically challenging for $|\delta m_3^2| \lesssim 10^{-8} \,{\rm eV}^2$, we will carry out the extrapolation of $\nu_e$ phase space distribution under the assumption of flavor equilibration to estimate the most optimistic bounds.

\subsection{Extrapolation of oscillation pattern}
\label{sec:extrapolation}
As we can see in Fig.~\ref{fig:rhoee}, the momentum distribution function of electron neutrinos ($\varrho_{ee}$) drops when the oscillations generated by the new \dmpd\ convert active neutrinos into the new states.
\fortepiano\ cannot compute the full numerical results for \dmpd\ smaller than $10^{-8}$~eV$^2$, but we can proceed in a different way.\footnote{
Incidentally, we note that for $\delta m_3^2 \lesssim 10^{-8}$~eV$^2$, CP-asymmetry contribution to the matter potential, which we have ignored, could become relevant (see Appendix~\ref{app:CP-asymmetry}).}
For this purpose, we rely on the idea that under the assumption of active-sterile equilibration due to collision term,
oscillations start later for smaller mass splittings, but the behavior of oscillations is the same for sufficiently small \dmpd\ values, for which \Neff\ is practically equal to the standard 3.044.
Notice that $\dmpd=10^{-8}$~eV$^2$ corresponds to $\Neff=3.049$,
and the deviation from 3.044 is expected to be even smaller for smaller \dmpd.

Let us describe the behavior of $\varrho_{ee}$ through a sigmoid function:
\begin{equation}
\label{eq:rhoee_sigmoid}
\varrho_{ee}(x, y, \dmpd)
=
\varrho_{ee}^{\rm std}(x, y)
\left[
1-A\left(1+\mathrm{erf}((\log_{10} x-\log_{10}x_c)/\Delta x)\right)
\right]
\end{equation}
where $\varrho_{ee}^{\rm std}$ is the standard case without pseudo-Dirac neutrinos and $\mathrm{erf}$ is the error function, while $A$, $x_c$ and $\Delta x$ are parameters to be determined, that depend on $y$ and $\dmpd$.

Fig.~\ref{fig:rhoee} also shows that the drop has similar amplitude and size, we therefore expect $\Delta x$ and $A$ to vary only slightly when selecting different values of $y$ and $\dmpd$.
Considering the binned results from the available \fortepiano\ runs, we have $\varrho_{ee}(x_i, y_j, \dmpd)$ over a variety of mass splittings and momenta.
We will indicate such binned values with $\varrho_{ee,i,j}(\dmpd)$.
For each pair $(y_j, \dmpd)$ we obtain $A$, $x_c$ and $\Delta x$ through a minimization algorithm (\texttt{minimize} from the \texttt{scipy.optimize} package) of the following $\chi^2$ function:
\begin{equation}
\label{eq:chi2_rhoee}
\chi^2(y_j, \dmpd)
=
\sum_{i=1}^{N_x}
\left(
\frac{\varrho_{ee}(x_i, y_j, \dmpd)-\varrho_{ee,i,j}(\dmpd)}{\sigma_x}
\right)^2
\end{equation}
where $\sigma_x=\varrho_{ee,0,j}$, i.e.\ the first value of $\varrho_{ee}$ obtained from the numerical calculation.
In this way, we are practically fitting percentage variations in $\varrho_{ee}$.
This helps to have easier convergence on the minimization for different values of $\varrho_{ee}$, which spans several orders of magnitude depending on the considered value of $y$.

\begin{figure}
\centering
\includegraphics[width=0.6\columnwidth]{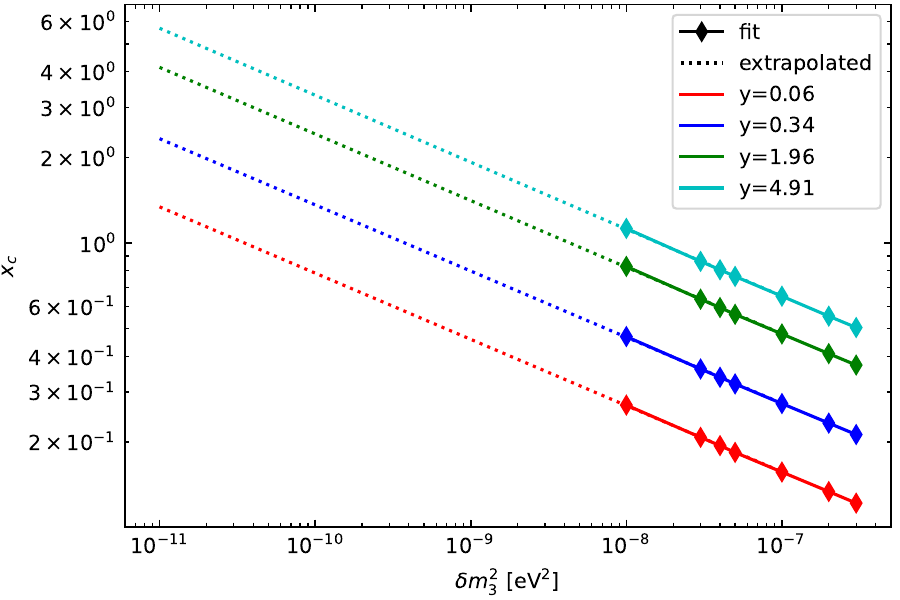}
\includegraphics[width=0.6\columnwidth]{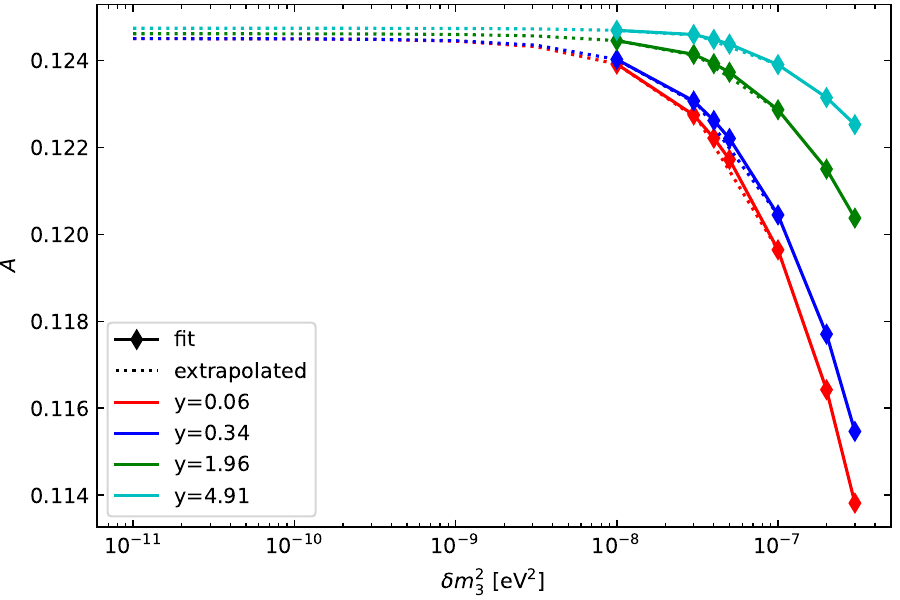}
\includegraphics[width=0.6\columnwidth]{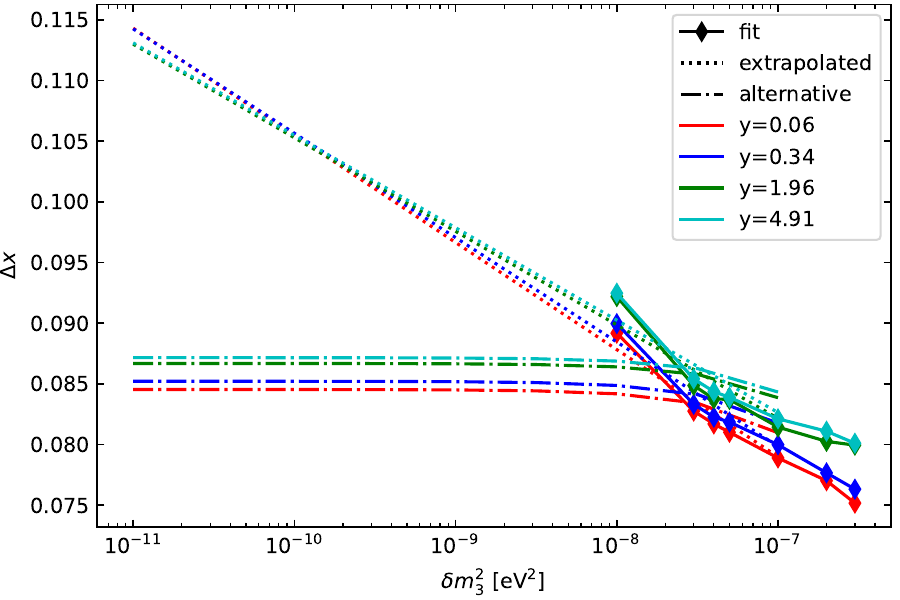}
\caption{\label{fig:xc_a_dx_fits}Best-fit values of $x_c$ (top panel), $A$ (middle panel) and $\Delta x$ (bottom panel) over a range of selected $y_j$ and \dmpd\ values, and the corresponding extrapolation at small mass splittings. For $\Delta x$, both adopted methods for extrapolation are shown.
}
\end{figure}

The results of the fit are partially summarized by the three panels in Fig.~\ref{fig:xc_a_dx_fits}.
As we can see, the $x_c$ dependence on \dmpd\ is practically linear in logarithmic space over the numerically accessible range, motivating its extrapolation towards smaller mass splittings.
In order to avoid important contaminations due to the electron-positron energy transfer to neutrinos,
we only consider the points corresponding to $\dmpd\leq3\times10^{-7}$~eV$^2$ when performing the fit.
Concerning $A$, the asymptotic value at small \dmpd\ seems to be very close to 0.125 for most values of $y$, consistently with a 25\% depletion of the active neutrino populations under complete flavor equilibration. We therefore extrapolate $A$ as a function of \dmpd\ instead of considering the logarithms:
in such way, at arbitrarily small \dmpd\ the values of $A$ do not deviate significantly from 0.125. This procedure assumes that complete flavor equilibration persists at smaller mass splittings, an assumption that may cease to hold when collisions become inefficient.
Finally, the values of $\Delta x$ are mildly growing for smaller \dmpd, but with a behaviour that is not clearly defined as in the case of $x_c$.
For the extrapolation, we adopt two different methods: either we perform a linear extrapolation depending on the logarithm of \dmpd\ (dotted lines), or on \dmpd\ itself (dashed-dotted lines).
We verified that the difference among the two methods is negligible when computing BBN observables, see Figs.~\ref{fig:deuterium} and \ref{fig:helium} in Section~\ref{sec:results}.

According to these results, we therefore reconstruct the expected behavior of $\varrho_{ee}$ at $\dmpd<10^{-8}$~eV$^2$ by adopting the definition in eq.~\eqref{eq:rhoee_sigmoid},
using the extrapolated values as described above.
Some examples of the reconstructed $\varrho_{ee}$ are shown in Fig.~\ref{fig:rhoee}.

\section{\label{sec:bbn}Big Bang nucleosynthesis in presence of pseudo-Dirac states}
The BBN process (see e.g.~\cite{Fields:2019pfx,Grohs:2023voo}) takes place when the universe was a few seconds to a few minutes old, and it consists in the production of light elements from an initial population mostly composed of protons and neutrons, electrons, photons and neutrinos.
The basic concept relates with the fact that while photons cool down, their average energy becomes smaller than the nuclear binding energies that maintain nucleons together, and light elements start to form.
The first element to be produced is deuterium, which consists in one proton plus one neutron.
Subsequent interactions of deuterium with free protons and neutrons generate tritium and helium-3, through which helium-4 is then built.
Since the latter is the most stable among the light nuclei, the whole BBN process basically consists in merging the initial population of protons and neutrons mostly into helium-4 nuclei.
At the end of BBN, the abundances of all the other light elements apart from free protons (hydrogen) remain subdominant.

While the final amount of deuterium, tritium, helium-3 and other heavier elements is mostly determined by how fast the nuclear reactions take place while the universe is expanding,
the final abundance of helium-4 almost exclusively depends on the initial availability of neutrons and protons, whose equilibrium relies on weak interactions.
In other words, free neutrons almost completely end up bound in helium-4 nuclei, regardless of how BBN takes place.
Since free neutrons are unstable and heavier than protons, weak interactions produce a higher abundance of protons than neutrons at the beginning of BBN.
Estimating the ratio between their abundances requires describing the following charged--current interactions~\cite{Serpico:2004gx,Pitrou:2018cgg}:
\begin{equation}
\begin{array}{crcllcrcllcrcl}
a)&n+\nu_e&\rightarrow& p+e^-,
&\qquad\qquad&
b)&n+e^+&\rightarrow& p+\bar\nu_e,
&\qquad\qquad&
c)&n&\rightarrow& p+e^-+\bar\nu_e  ,
 \\
d)&p+e^-&\rightarrow& n+\nu_e,
&\qquad\qquad&
e)&p+\bar\nu_e&\rightarrow& n+e^+,
&\qquad\qquad&
f)&p+e^-+\bar\nu_e&\rightarrow& n .
\\
\end{array}
\label{eq:np_rates}
\end{equation}
It is interesting to notice that these interactions involve the presence of electron neutrinos and antineutrinos.
This special role of electron neutrinos and antineutrinos separates them from the rest of active or sterile neutrino states, which only influence BBN through the total energy density of the universe, or equivalently the expansion rate at the time of BBN.
Having a similar total energy density of neutrinos (similar \Neff) does not necessarily imply similar final light element abundances after BBN if the composition of neutrino flavors is modified.
Since the presence of active-sterile neutrino oscillations with the new pseudo-Dirac state may significantly reduce the amount of electron neutrinos, this means that BBN observations may probe pseudo-Dirac states in a totally different way than neutrino decoupling alone.
In particular, as we can notice from Fig.~\ref{fig:rhoee}, for small values of \dmpd, a significant depletion of electron neutrinos and antineutrinos is generated around the BBN temperatures.
Such depletion has a large impact on neutron-proton conversion rates even when \Neff\ is practically stable around 3.044 (Fig.~\ref{fig:Neff}),
thus opening new interesting possibilities to constrain \dmpd.

The suppression of the electron neutrino/antineutrino momentum distribution function directly modifies the neutron-proton conversion reactions reported in Eq.~\eqref{eq:np_rates}.
If we ignore the first-order corrections, a simple way to write the reaction strength relies on the Born rates, tree level estimates obtained with V-A theory and infinite nucleon mass. For example, if we consider reactions $a)$ and $d)$ from Eq.~\eqref{eq:np_rates}, the formulas read~\cite{Serpico:2004gx,Pitrou:2018cgg}:
\begin{eqnarray}
\Gamma_{n+\nu_e\rightarrow p+e^-}
&=&
\frac{G^2_F(C_V^2+3C_A^2)}{2\pi^3}
\int_{p_{\min}}^\infty dp \,p^2 E_\nu^2\,\varrho_{ee}(E-\Delta)\,[1-f_e(E)],
\label{eq:born_rate_a}
\\
\Gamma_{p+e^-\rightarrow n+\nu_e}
&=&
\frac{G^2_F(C_V^2+3C_A^2)}{2\pi^3}
\int_{p_{\min}}^\infty dp \,p^2 E_\nu^2\,[1-\varrho_{ee}(E-\Delta)]\,f_e(E),
\label{eq:born_rate_b}
\end{eqnarray}
where $f_e(E)$ is the electron phase space distribution function with energy $E$ and momentum $p$,
$\Delta=m_n-m_p$ is the difference between neutron and proton masses, $E_\nu = E - \Delta$ is the electron neutrino energy, and $p_{\min}=\sqrt{\Delta^2-m_e^2}$.
The coefficients $C_V$ and $C_A$ denote the nucleon vector and axial couplings, respectively.
Looking at these expressions, we can infer that the $\varrho_{ee}$ or $\bar\varrho_{ee}$ suppression acts in two ways:
\begin{itemize}
\item If we consider reactions $a)$, $e)$, $f)$, with electron (anti)neutrinos in the initial state, the reactions are suppressed proportionally to the momentum distribution function $\varrho_{ee}$ or $\bar\varrho_{ee}$ because of the smaller number of particles that can take part in the interaction.

\item When electron (anti)neutrinos are in the final state [reactions $b)$, $c)$, $d)$], the corresponding rates contain the Pauli blocking factor $(1-\bar\varrho_{ee})$ for $b)$ and $c)$, or $(1-\varrho_{ee})$ for $d)$.
\end{itemize}

Assuming for simplicity a homogeneous decrease of the momentum distribution function by approximately 25\% over the entire momentum range, as we can infer from Fig.~\ref{fig:xc_a_dx_fits}, we would have a corresponding suppression by 25\% if (anti)neutrinos are in the initial state.
On the other hand, since $\varrho_{ee},\bar\varrho_{ee}\leq0.5$, the relative increase in the Pauli blocking factor must be at most 25\%.
As a consequence, reactions $a)$, $e)$, $f)$ are expected to have a decreased rate, while it is increased for reactions $b)$, $c)$, $d)$.
Overall, the balance depends on which process dominates and how much they are suppressed/increased.
If we consider the real case, however, the suppression/increase takes place at a specific time, when pseudo-Dirac oscillations become effective.
If the momentum distribution suppression reduces the neutron to proton rates [$a)$ to $c)$ in Eq.~\eqref{eq:np_rates}] more than the proton to neutron rates [$d)$ to $f)$], BBN takes place with more neutrons available and the final helium-4 and deuterium abundances are higher.

\begin{figure}
\centering
\includegraphics[width=0.75\columnwidth]{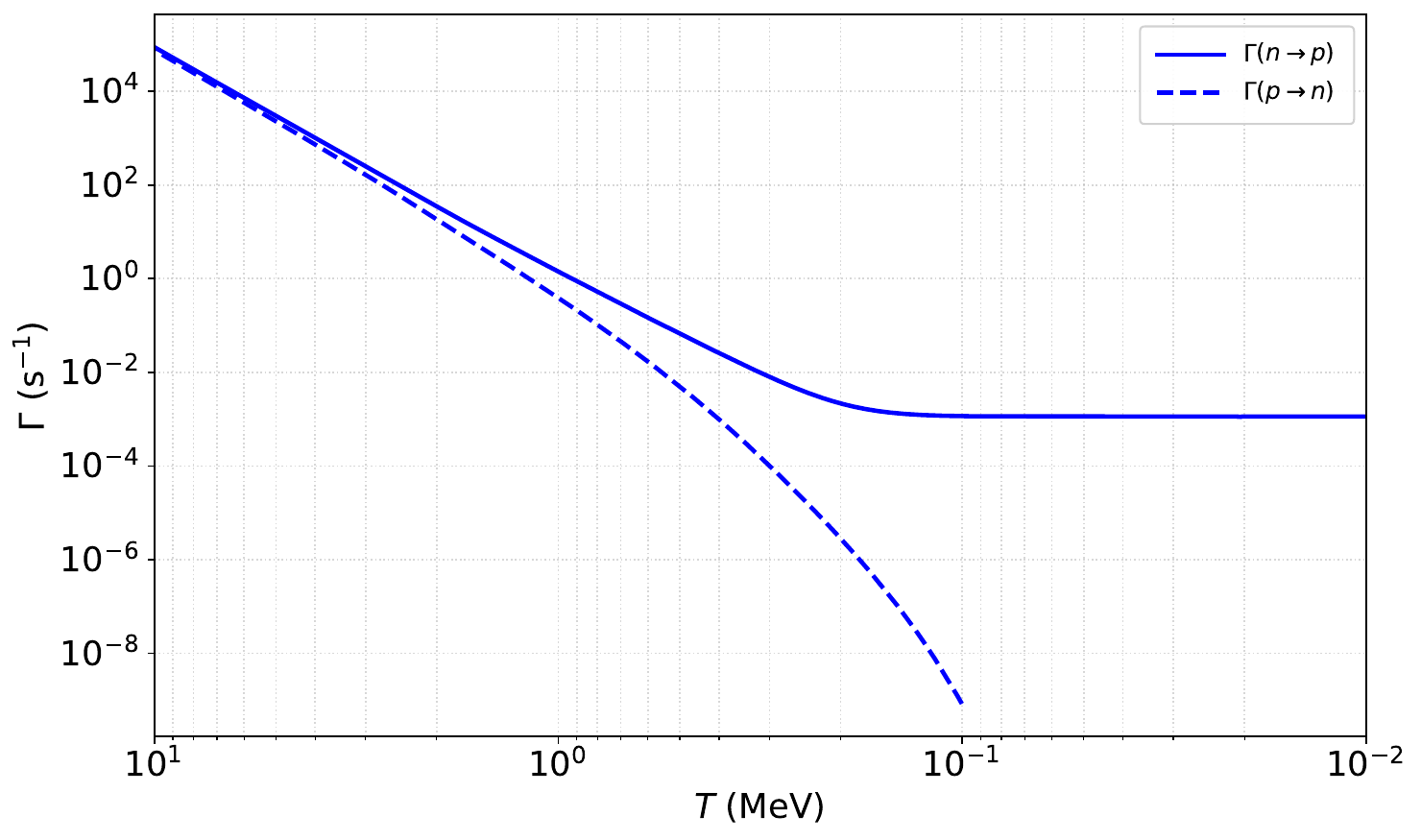}
\includegraphics[width=0.75\columnwidth]{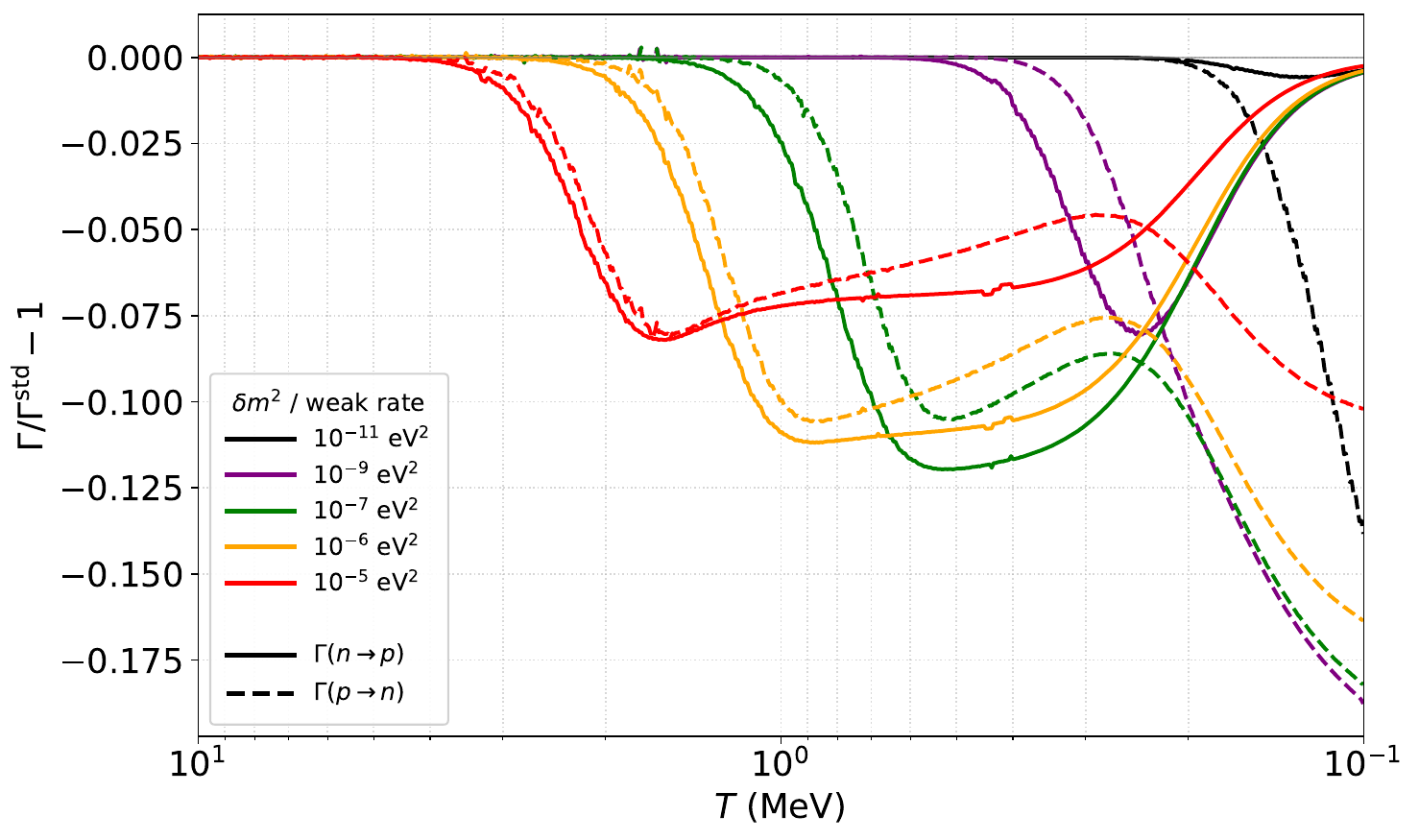}
\caption{
Total rates (top panel) for the $n\rightarrow p$ (solid lines) and $p \rightarrow n$ (dashed lines) reactions for the standard case without pseudo-Dirac neutrinos and its relative differences (bottom panel) to five cases with $\dmpd=10^{-11}$ (black), $10^{-9}$ (purple), $10^{-7}$~eV$^2$ (green), $10^{-6}$~eV$^2$ (yellow) and $10^{-5}$~eV$^2$ (red).
When $T<0.1$~MeV, the already decreasing $p\rightarrow n$ rate is set to 0, while the $n\rightarrow p$ rate is defined by the experimental neutron decay width in all cases. The cases $\delta m^2_3 = 10^{-11}$ and $10^{-9}\,{\rm eV^2}$ are obtained with the extrapolation procedure of Section~\ref{sec:extrapolation}, assuming complete flavor equilibration.
\label{fig:nprates}}
\end{figure}

\begin{figure}
\centering
\includegraphics[width=0.65\columnwidth]{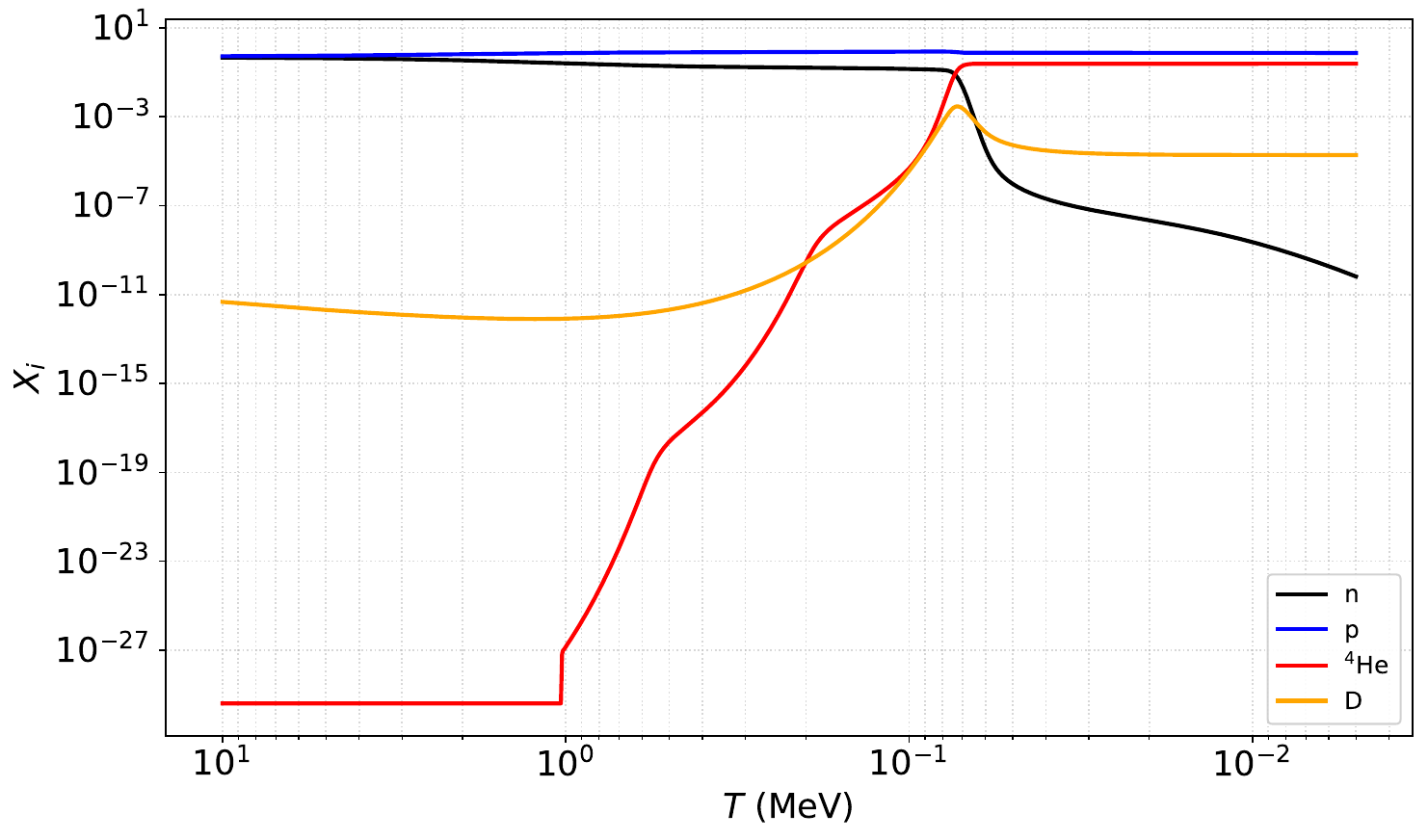}
\includegraphics[width=0.65\columnwidth]{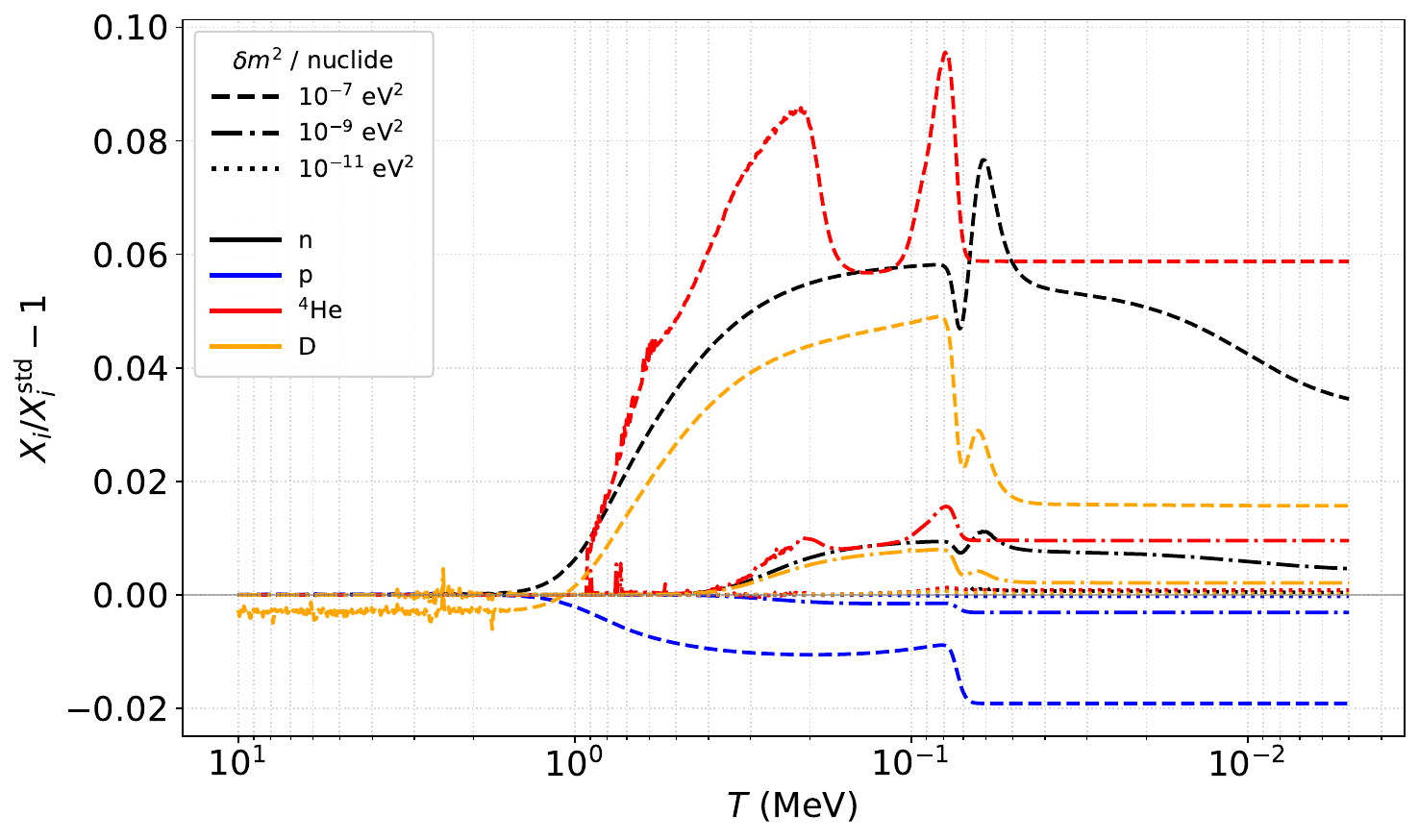}
\includegraphics[width=0.65\columnwidth]{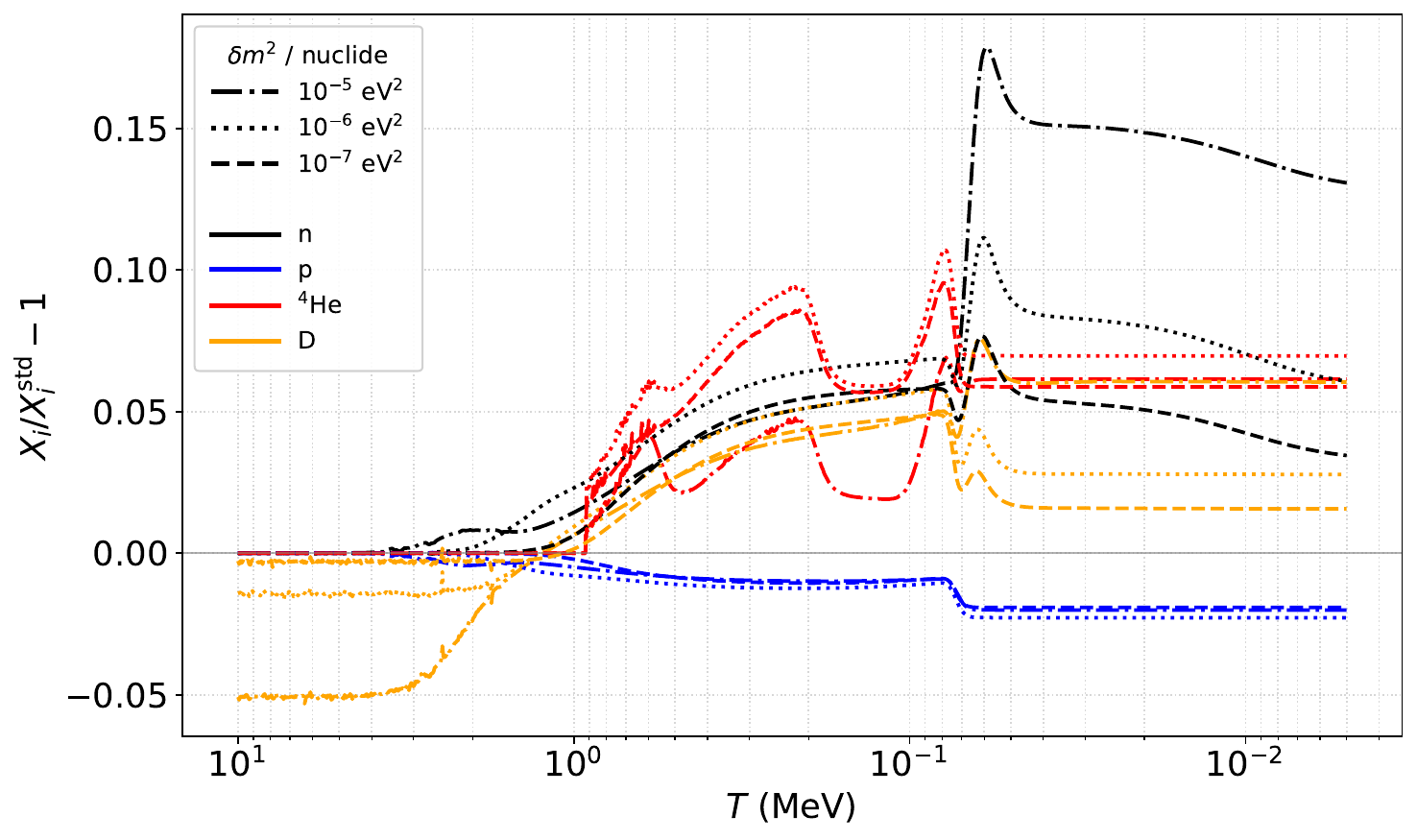}
\caption{\label{fig:nuclides_rel_diff}Nuclides evolution and variation in the relative abundances of selected nuclides for different cases of pseudo-Dirac neutrinos, with respect to the scenario where no pseudo-Dirac states are present, shown in the top panel.
In the central panel we show small values of \dmpd\ ($10^{-11}$~eV$^2$, $10^{-9}$~eV$^2$, $10^{-7}$~eV$^2$), for which the variations in \Neff\ are small, while in the bottom panel we consider larger \dmpd\ values ($10^{-7}$~eV$^2$, $10^{-6}$~eV$^2$, $10^{-5}$~eV$^2$). Extrapolated cases as in Fig.~\ref{fig:nprates}.
}
\end{figure}

We show in Fig.~\ref{fig:nprates} the total $n\rightarrow p$ and $p\rightarrow n$ rates and the relative difference between the rates obtained for some given \dmpd\ values and the standard case ($\dmpd=0$),
while in Fig.~\ref{fig:nuclides_rel_diff} we plot the evolution of abundances in the standard case and the relative difference in selected nuclide abundances (neutrons, protons, deuterium and helium-4) in the same cases.
At late times, since neutron decay, indicated above as reaction $c)$, is normalized to the observed neutron lifetime $\tau_n = (879.4 \pm 0.6)$~s~\cite{Gariazzo:2021iiu} (see also \cite{Zyla:2020zbs}) there is no difference between the different pseudo-Dirac mass splittings, hence in Fig.~\ref{fig:nprates} all lines converge to the same value.
The same figure also shows that, at temperatures above $\sim0.3$~MeV, the suppression of $p\rightarrow n$ rates is less pronounced than the one for $n\rightarrow p$ rates: this results in more efficient processes that produce neutrons, and indeed Fig.~\ref{fig:nuclides_rel_diff} shows that the neutron abundance increases for all cases.
The two panels of the latter figure also show that the higher abundance of neutrons is converted in an equivalently larger abundance of helium-4 at the peak BBN production ($T\simeq0.07$~MeV).
The deuterium abundance, which starts at slightly different values at high $T$ because it depends on the Hubble expansion rate at the beginning of BBN, and consequently on \Neff, is also larger in all cases when pseudo-Dirac states are present.

The suppression of weak rates starts at earlier times (larger $T$) for larger values of \dmpd, as expected.
We can also notice from Fig.~\ref{fig:nprates} that for larger \dmpd\ the suppression is less pronounced and there is less difference between the $p\rightarrow n$ and $n\rightarrow p$ rates: this is related to the fact that the momentum distribution functions of all neutrinos are increased by the energy transfer with the thermal plasma, that generate a higher \Neff, as we have already noticed from Fig.~\ref{fig:rhoee}.
Interestingly, this means that the neutron abundance before the peak production of deuterium (happening at $T\simeq0.08-0.07$~MeV) is slightly lower for $\dmpd=10^{-5}$~eV$^2$ than it is for the $10^{-6}$~eV$^2$ case, and consequently the helium-4 abundance is also decreased.

\begin{figure}
\centering
\includegraphics[width=0.8\columnwidth]{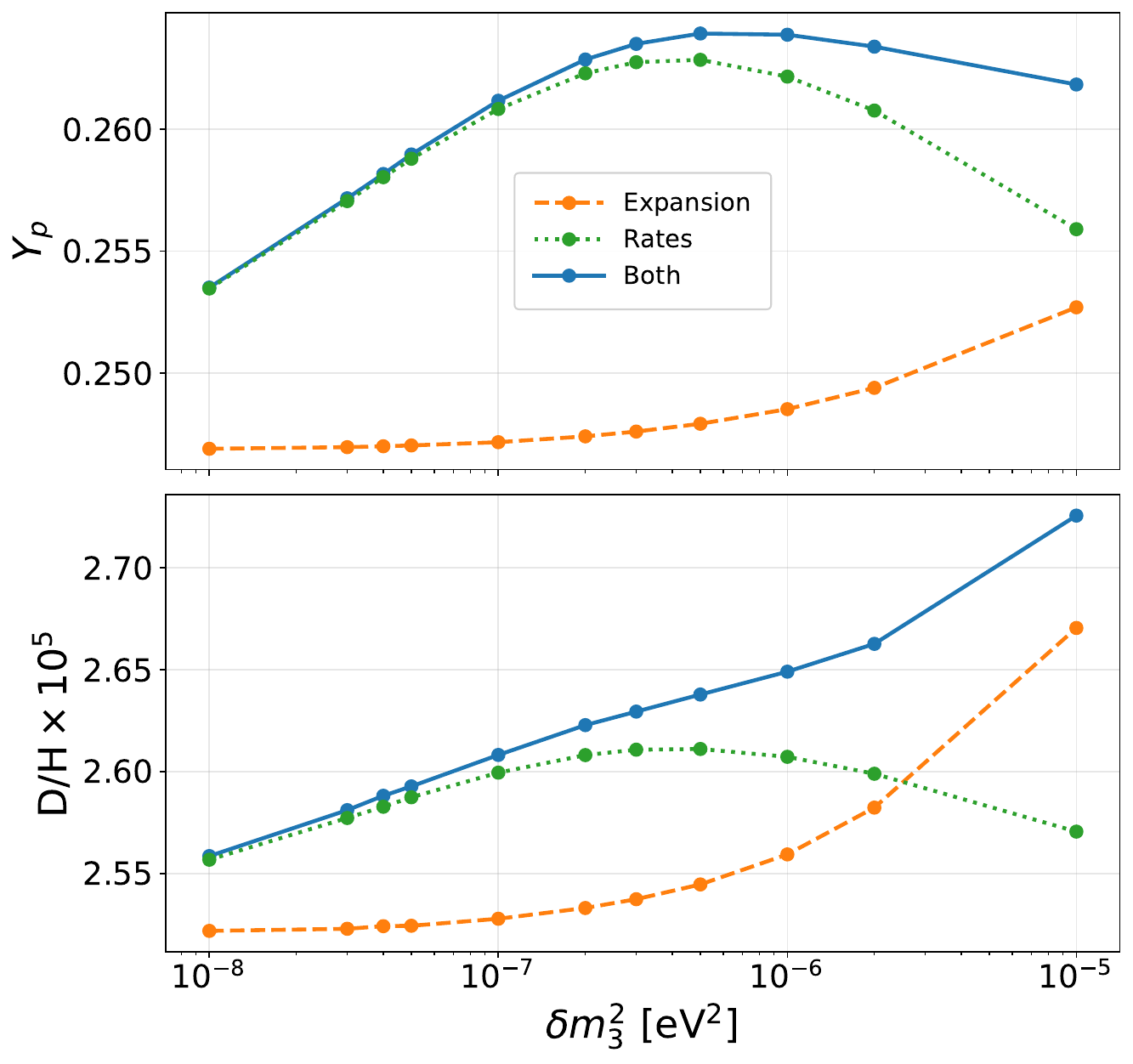}
\caption{\label{fig:bbn_contribs}
Helium-4 (top panel) and deuterium (bottom panel) abundances as a function of \dmpd, obtained by considering separately the effect of expansion (orange), of weak rates (green) or both effects at the same time (blue).}
\end{figure}

In order to better distinguish the effect of the modified neutrino distribution on weak rates from the background expansion, in Fig.~\ref{fig:bbn_contribs} we show the evolution of the helium and deuterium abundances as functions of $\dmpd$ in three different cases:
in orange, we plot a calculation that takes into account the modified expansion rate but standard weak rates, in green we show the effect of modified weak rates but standard expansion rate, and finally the blue line shows the total calculation taking into account both effects.
The plot shows clearly that at low mass splittings the expansion rate is subdominant (\Neff\ is almost constant) and the variation in both helium and deuterium is due to the modified weak rates.
When the expansion changes significantly, both abundances increase, in particular deuterium.
At higher \dmpd, instead, the effect of weak rates tends to decrease both abundances, so the combined effect depends on which of the two contributions dominates: for helium, the decrease due to weak rates dominates, while in the deuterium case, the increase due to expansion is stronger.

Finally, we want to stress the fact that Fig.~\ref{fig:nuclides_rel_diff} shows several fluctuations in the relative abundances with respect to the standard case without pseudo-Dirac neutrinos.
The peaks and oscillations taking place at $T<0.1$~MeV correspond to the peak of deuterium abundance and the subsequent fast drop in free neutrons which are bound into elements such as helium-3 and helium-4.
This moment happens at slightly different times in the different scenarios, hence the wiggles in the plots.
On the other hand, the features observed in the helium-4 lines at temperatures approximately between 1~MeV and 0.1~MeV are due to slightly different evolution patterns, which however correspond to extremely suppressed helium-4 abundances, which are still at the level of $10^{-5}$ when $T\sim0.1$~MeV.

In summary, the scenario with pseudo-Dirac neutrinos generically predicts higher deuterium and helium-4 abundances than the standard case, as we will see in the following section.
In order to obtain constraints on the pseudo-Dirac mass splitting, we compare the predicted abundances with deuterium and helium-4 observations. For deuterium we adopt the recommended best-fit value compiled in the latest update of the Particle Data Group~\cite{ParticleDataGroup:2026aaa}. For helium-4, we consider both the PDG determination and the recent measurement from the Large Binocular Telescope (LBT) $Y_p$ Project~\cite{Aver:2026dxv}. The latter has a significantly smaller uncertainty and therefore provides a more restrictive observational benchmark. Following standard conventions, the primordial abundances are quantified via the $^4\mathrm{He}$ mass fraction, $Y_p$, and the deuterium number density relative to hydrogen, $\mathrm{D}/\mathrm{H}$. The corresponding observational benchmarks, with uncertainties quoted at the $1\sigma$ level, are
\begin{equation}
    Y_p^{\rm PDG} = 0.245 \pm 0.003, 
    \qquad
    Y_p^{\rm LBT} = 0.2458 \pm 0.0013,
    \qquad
    \mathrm{D}/\mathrm{H} = (2.508 \pm 0.029) \times 10^{-5}.
    \label{eq: abundances}
\end{equation}

For the numerical calculations of BBN, we employ a modified version of the \parthenope\ code~\cite{Consiglio:2017pot,Pisanti:2007hk,Gariazzo:2021iiu}, which is configured to read some of the \texttt{FortEPiaNO} output files. Specifically, \parthenope\ reads the evolution of the total plasma and the neutrino energy densities, and the evolution of the electron neutrino distribution function. Throughout our BBN calculations, we fix the baryon-to-photon ratio to the Planck best-fit value, $\eta_{10}\equiv10^{10}n_B/n_\gamma=6.115$ \cite{Planck:2018vyg}.
We recall that in our calculations, neutrinos and antineutrinos share the same momentum distribution functions and no neutrino asymmetries are present.

\section{\label{sec:results}Constraints on pseudo-Dirac states}

Once we have studied the underlying physics governing pseudo-Dirac oscillations in the early Universe and their impact on the neutron-to-proton conversion rates, we now turn to the resulting bounds on the pseudo-Dirac mass splittings. As commented before, we focus on two particular observables: the primordial deuterium abundance, and the helium-4 mass fraction. The former is sensitive to the expansion history and to the efficiency of deuterium burning, while the latter is especially sensitive to the neutron abundance prior to BBN. 

\begin{figure}
\centering
\includegraphics[width=\columnwidth]{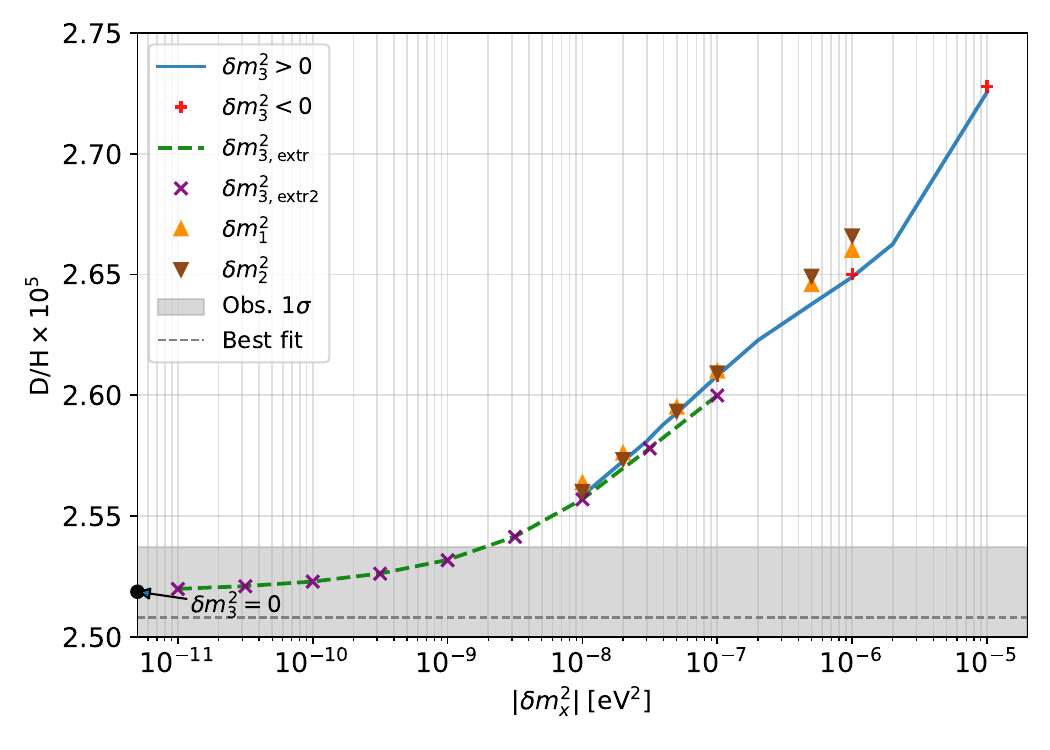}
\caption{\label{fig:deuterium}Deuterium abundance as a function of the neutrino mass-squared difference $|\delta m_x^2|$. Lines represent the results obtained for a positive \dmpd, using direct \fortepiano\ results (in blue) or the extrapolation method (dashed green).
The markers indicate alternative cases (negative \dmpd, alternative extrapolation formula, $\delta m_{1,2}^2$).
The horizontal dashed gray line and the corresponding gray band show the current measurement with 1$\sigma$ uncertainty of the deuterium abundance as reported by \cite{ParticleDataGroup:2026aaa}.}
\end{figure}

\begin{figure}
\centering
\includegraphics[width=\columnwidth]{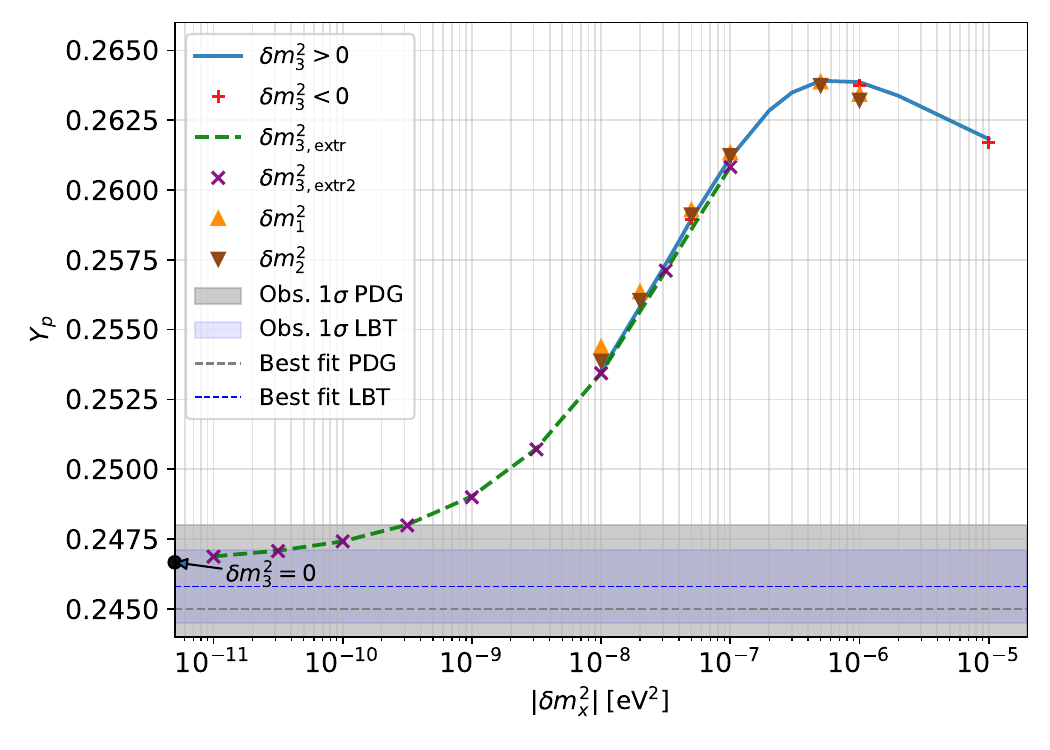}
\caption{\label{fig:helium}Same as Fig.~\ref{fig:deuterium}, but for the helium-4 mass fraction. The horizontal dashed gray line and the corresponding gray band show the current measurement of the helium-4 mass fraction with $1\sigma$ uncertainty as reported by the Particle Data Group~\cite{ParticleDataGroup:2026aaa}. 
The horizontal dashed blue line and the corresponding blue band show the recent determination from the LBT $Y_p$ Project~\cite{Aver:2026dxv}.}
\end{figure}

Figs.~\ref{fig:deuterium} and~\ref{fig:helium} show the predicted values of $\text{D}/\text{H}$ and $Y_p$, respectively, as functions of $\left|\delta m_x^2\right|$, where the index $x=1,2,3$ labels the three possible pseudo-Dirac mass splittings (one nonzero $|\delta m_x^2|$ at a time). The standard case without pseudo-Dirac oscillations is recovered in the limit $\delta m_x^2=0$. For sufficiently small splittings, the active--sterile conversion takes place too late to appreciably modify the BBN epoch, and the predicted abundances approach their standard values. Conversely, as $\left|\delta m_x^2\right|$ increases, the conversion occurs earlier and the deviation from the standard BBN prediction becomes progressively larger. The comparison with the observationally inferred abundances therefore allows us to place an upper bound on the mass splitting.

To quantify the agreement between our predictions and the observed primordial abundances, we assume Gaussian likelihoods and compute
\begin{equation}
    \chi_X^2(|\delta m_3^2|)= \left( \frac{X(|\delta m_3^2|)-\hat{X}}{\sigma_X} \right)^2,
    \label{eq:chi2}
\end{equation}
where $X$ denotes either $Y_p$ or $\mathrm{D/H}\times 10^5$, and the corresponding observational central values $\hat{X}$ are given in Eq.~\eqref{eq: abundances}. The uncertainties are obtained by adding the theoretical and observational errors in quadrature, $\sigma_X^2=(\sigma_X^{\rm th})^2+(\sigma_X^{\rm obs})^2$, the latter being given in Eq.~\eqref{eq: abundances}. We adopt theoretical uncertainties of $\sigma_{Y_p}^\mathrm{th} = 0.00015$~\cite{Gariazzo:2021iiu} and $\sigma_{\mathrm{D/H} \times 10^5}^\mathrm{th}=0.06$~\cite{Pisanti:2020efz} (we consider that the baryon density is known exactly). For each observable, the discrepancy in units of standard deviations is given by $\sqrt{\chi_X^2}$.

Let us first consider the deuterium abundance shown in Fig.~\ref{fig:deuterium}. The behaviour of $\text{D}/\text{H}$ is closely related to the expansion history during BBN. An increase in the radiation energy density enhances the Hubble rate and reduces the time available for nuclear reactions to burn deuterium into heavier nuclei. As a result, scenarios with larger $N_{\rm eff}$ generally predict a larger final deuterium abundance. In the pseudo-Dirac case, this effect becomes relevant when the active--sterile conversion occurs early enough for the sterile population to modify the neutrino energy density and the photon--neutrino thermal history. This explains the upward trend of $\text{D}/\text{H}$ at large $\left|\delta m_x^2\right|$, where the conversion takes place earlier and the departure from the standard value of $N_{\rm eff}$ becomes more significant. 

On the other hand, for small mass splittings, the impact on deuterium can only come indirectly from the distortion of the weak rates and the resulting change in the neutron abundance. However, once nuclear reactions become efficient, the final deuterium abundance is mostly determined by the competition between nuclear burning and the expansion rate. Since $N_{\rm eff}$ is practically unchanged in this region, the shift in $\text{D}/\text{H}$ remains moderate.
Focusing on the blue solid line, we find that values of $|\delta m_3^2|$ above $10^{-8}\,{\rm eV}^2$, where direct \texttt{FortEPiaNO} calculations are available, produce appreciable deviations from the standard deuterium abundance. However, for $|\delta m_3^2|=10^{-8}\,{\rm eV}^2$, the predicted abundance differs from observations by only $0.76\sigma$, as quantified using Eq.~\eqref{eq:chi2}. A discrepancy of approximately $1.96\sigma$, corresponding to the two-sided 95\% confidence threshold, is reached at $|\delta m_3^2|\sim5\times10^{-7}\,{\rm eV}^2$. This limited sensitivity is mainly due to the large theoretical uncertainty. Under the assumption of flavor equilibration, a comparison of the extrapolated prediction with the observational $1\sigma$ band suggests an optimistic sensitivity around $\dmpd\sim2\times10^{-9}\mbox{ eV}^2$. However, this estimate does not account for the theoretical uncertainty and should not be interpreted as an exclusion bound.
As we will discuss below, deuterium is less sensitive than helium-4 to the low-splitting region, with the latter providing stronger constraints.

The helium-4 abundance, shown in Fig.~\ref{fig:helium}, is more constraining. As we have seen in the previous section, the depletion of the electron neutrino and antineutrino spectra changes the balance of the $n\leftrightarrow p$ rates in such a way that more neutrons survive until nuclear reactions become efficient. Therefore, since almost all surviving neutrons are eventually incorporated into $^4{\rm He}$, the resulting helium-4 mass fraction increases with respect to the standard prediction. This makes $Y_p$ sensitive to pseudo-Dirac effects even in the region where $N_{\rm eff}$ is converging to its standard value. Consequently, even moderate distortions of the weak rates can produce shifts in $Y_p$ that are large enough to be constrained by current observations. 

Again, we see that values of $|\delta m_3^2|$ above $10^{-8}\,{\rm eV}^2$, where direct \texttt{FortEPiaNO} calculations are available (the blue solid line), are strongly disfavoured by helium-4 observations. In particular, for $|\delta m_3^2|=10^{-8}\,{\rm eV}^2$, the predicted helium-4 abundance differs from the PDG and LBT determinations by $2.83\sigma$ and $5.89\sigma$, respectively.
Regarding the optimistic bound obtained from extrapolation, using the PDG determination of $Y_p$, we infer that splittings above roughly
$|\delta m_3^2|\sim 3\times10^{-10}\,{\rm eV}^2$
could be probed under the assumption of complete flavor equilibration. 
The recent LBT determination, due to its smaller uncertainty, provides a more restrictive benchmark and pushes the corresponding sensitivity down by about one order of magnitude, to roughly
$|\delta m_3^2|\sim 3\times 10^{-11}\,{\rm eV}^2$. These extrapolated estimates are based on comparisons with the observational $1\sigma$ bands and should not be interpreted as statistically established exclusion limits. We therefore expect the actual sensitivity to lie between that established by our direct calculations and the optimistic extrapolated estimate, although its precise value cannot be determined without a dedicated numerical analysis of the low-splitting regime.

As the mass splitting increases, the helium-4 prediction continues to increase as the conversion moves deeper into the epoch in which the neutron-to-proton ratio is being fixed. In this range, the depletion of the electron-neutrino and antineutrino spectra still provides the dominant effect.

For even larger splittings, however, the curve shows a mild flattening and eventually a slight decrease. This behaviour occurs well inside the region already disfavoured by helium-4, and therefore it does not affect the sensitivity at smaller splittings. As anticipated from the discussion of the weak rates, it reflects the transition from a late-conversion regime to an early-conversion regime. When $\left|\delta m_x^2\right|$ is sufficiently large, active--sterile conversion starts while residual weak interactions and entropy transfer from the electromagnetic plasma are still relevant. Collisions can then partially repopulate the active sector, and the electron-neutrino spectra are shaped by the full thermal history rather than by a simple late-time depletion. Consequently, the rate-induced enhancement of the neutron abundance no longer grows monotonically with the splitting, while the accompanying change in $N_{\rm eff}$ also contributes through the expansion rate.

Several features of Figs.~\ref{fig:deuterium} and~\ref{fig:helium} indicate that the above conclusion is robust. First, the results obtained with negative $\delta m_3^2$ are very close to those obtained for positive $\delta m_3^2$. This confirms that, in the pseudo-Dirac regime considered here, the BBN observables are mainly sensitive to $\left|\delta m_3^2\right|$, rather than to the sign of the splitting. This is consistent with the absence of a relevant resonant matter effect in the nearly maximal mixing limit.

Second, we see that the two prescriptions adopted for the extrapolation of $\Delta x$ lead to nearly indistinguishable abundances, both for $\text{D/H}$ and for $Y_p$. This is particularly important because the helium-4 bound lies in the region where direct \fortepiano\ runs become numerically challenging. The agreement between the two extrapolation methods indicates that the predicted abundances are relatively insensitive to the assumed evolution of the transition width $\Delta x$. However, both methods rely on the same assumption regarding the asymptotic depletion amplitude, and therefore do not account for the possibility of incomplete flavor equilibration at smaller mass splittings.

Notice that the points obtained by switching on $\delta m_1^2$ or $\delta m_2^2$ instead of $\delta m_3^2$ provide an additional consistency check in the region where direct \texttt{FortEPiaNO} calculations are available. They follow the same qualitative trend as the $\delta m_3^2$ case: larger pseudo-Dirac splittings produce larger deviations from the standard BBN abundances. Since the first two pseudo-Dirac pairs project onto the electron flavour with different PMNS weights, the precise numerical response is not expected to be identical to the $\delta m_3^2$ case, particularly if complete flavor equilibration is no longer achieved. A dedicated analysis would therefore be needed to determine the corresponding low-splitting sensitivities. In this work, we focus on the third pseudo-Dirac pair, for which the existing experimental constraints are significantly weaker.

\section{\label{sec:conclusions}Conclusions}

In this work, we have studied the impact of pseudo-Dirac neutrinos on Big Bang Nucleosynthesis, assuming maximal active--sterile mixing and one nonzero pseudo-Dirac mass splitting $\delta m_j^2$ at a time. We have implemented the corresponding effective ($3+1$) Hamiltonian in \fortepiano\ in order to follow the momentum-dependent evolution of the neutrino density matrix, and we have used the resulting neutrino spectra and thermal history as input for \parthenope\ to compute the primordial light-element abundances.

The main effect of pseudo-Dirac neutrinos is the conversion of active neutrinos into sterile states. For sufficiently large splittings, oscillations start when neutrinos are still partially coupled to the thermal plasma, so that this conversion can modify the total radiation density and therefore the expansion rate, leading to an increase in $N_{\rm eff}$. However, we have shown that BBN is also sensitive to a different effect: the depletion of electron neutrino and antineutrino momentum distributions, which modifies the weak rates and changes the neutron abundance before the onset of nuclear burning.

By separating the effect of the modified expansion rate from the effect of the modified weak rates, we have shown that the latter dominates the helium-4 response throughout the region relevant for the bound. The deuterium abundance is more sensitive to the expansion history at large splittings, where the growth of $N_{\rm eff}$ becomes appreciable, but it is also affected by the modification of the weak rates at small splittings, where $N_{\rm eff}$ remains close to standard.

Comparing our predictions with the observed primordial deuterium and helium-4 abundances, we can conclude that, under the assumption of maximal mixing, 
the directly calculated values of $|\delta m_3^2|\gtrsim 10^{-8}\,{\rm eV}^2$ are excluded at least  at $99.5$\% ($2.83\sigma$) confidence level 
by primordial helium-4 abundance measurements. In particular, for $|\delta m_3^2|=10^{-8}\,{\rm eV}^2$, the predicted helium-4 abundance differs from the PDG and LBT determinations by $2.83\sigma$ and $5.89\sigma$, respectively, whereas deuterium shows a discrepancy of only $0.76\sigma$. This difference in sensitivity is mainly due to the larger theoretical uncertainty in the deuterium abundance, while the theoretical uncertainty in helium-4 is much smaller than the observational uncertainties.
Since direct calculations with \fortepiano\ for $|\delta m_3^2| < 10^{-8}\,{\rm eV}^2$ are numerically challenging, we have extrapolated the electron neutrino phase space distribution under the assumption of flavor equilibration, $n_{\nu_e} \simeq n_{\nu_\mu} \simeq n_{\nu_\tau} \simeq n_{\nu_s}$. Using the recent LBT determination of primordial helium-4 abundance, this extrapolation suggests an optimistic sensitivity down to  $|\delta m_3^2| \sim 3\times10^{-11}\,{\rm eV}^2$. However, this estimate relies on the assumption of complete flavor equilibration and should not be interpreted as a statistically established exclusion bound. 
Furthermore, to explore $|\delta m_j^2| \lesssim 10^{-8}\,{\rm eV}^2$, it may also be necessary to consider CP-asymmetry contribution to the matter potential.
We therefore expect the actual bound to lie between $10^{-8}\,{\rm eV}^2$ and the optimistic estimate quoted above. 
This expectation is motivated by the decreasing efficiency of residual collisions at later times, which may prevent complete flavor equilibration. We will leave this endeavor for future study.

Finally, the extrapolated predictions are stable under the two prescriptions adopted for the transition width, within the assumption of complete flavor equilibration, and are essentially insensitive to the sign of $\delta m_3^2$, consistently with the absence of a relevant resonant matter effect in the pseudo-Dirac limit. The cases with $\delta m_1^2$ and $\delta m_2^2$, computed in the region where direct \fortepiano\ runs are available, show the same qualitative trend as $\delta m_3^2$. However, their behavior at smaller splittings may differ due to their distinct electron-flavor projections. We therefore do not attempt to infer dedicated low-splitting bounds for these pairs, which are already subject to stringent solar-neutrino constraints.
Our main results thus focus on the third pseudo-Dirac pair, where the current constraints are much weaker and BBN provides the most significant improvement over existing constraints.

\begin{acknowledgments}
We thank O.\ Pisanti, J.\ Froustey, M.\ Hirsch and J.W.F.\ Valle for useful discussions.
The authors acknowledge the Center for Theoretical Underground Physics and Related Areas (CETUP* 2025 and 2026) and the Institute for Underground Science at Sanford Underground Research Facility (SURF) for hospitality and for providing a conducive environment where the work was conceived and completed.
C.S.F.\ acknowledges the support by Fundação de Amparo à Pesquisa do Estado de São Paulo (FAPESP) Contract No. 2019/11197-6 and Conselho Nacional de Desenvolvimento Científico e Tecnológico (CNPq) under Contract No.\ 304917/2023-0. 
He further acknowledges the support from the ICTP through the Associates Programme (2023-2028) when this work was being finalized.
Y.P.\ acknowledges the support by the DFG Collaborative Research Institution Neutrinos and Dark Matter in Astro- and Particle Physics (SFB 1258).
At IFIC Valencia, this work was supported by the Spanish grants PID2023-147306NB-I00 and CEX2023-001292-S (MCIU/AEI/10.13039/501100011033).
J.M.\ is supported by the grant FPU24/00735.
S.G.\ also acknowledges financial support through the Ram\'on y Cajal contract RYC2023-044611-I funded by MICIU/AEI/10.13039/501100011033 and FSE+, and the Research grant TAsP (Theoretical Astroparticle Physics) funded by the Italian Istituto Nazionale di Fisica Nucleare (INFN).
\end{acknowledgments}

\appendix

\section{CP-asymmetry contribution to matter potential}\label{app:CP-asymmetry}

For temperatures below the muon mass, the CP-asymmetry contribution to the matter potential is given by~\cite{Notzold:1987ik}
\begin{eqnarray}
a_{\rm CP} & = & \pm c_{1}YG_{F}T^{3},\label{eq:CP_matter_potential}
\end{eqnarray}
where
\begin{eqnarray}
c_{1} & = & \sqrt{2}\frac{2\pi^{2}}{45}g_{\star S}\left(T\right),
\end{eqnarray}
with $g_{\star S}\left(T\right)$ the entropy relativistic degrees
of freedom. The plus (minus) sign is for neutrinos (antineutrinos), and $Y$ is some
combination of the number density asymmetry $n_{i}-n_{\bar{i}}$ of
thermal bath particles normalized by the cosmic entropy density $s=\frac{2\pi^{2}}{45}g_{\star S}\left(T\right)T^{3}$.

For the electron neutrino, we have, after imposing electric charge neutrality condition $Y_{\Delta p} = Y_{\Delta e}$~\cite{Notzold:1987ik}
\begin{eqnarray}
Y & = & 2Y_{\Delta\nu_{e}}+Y_{\Delta\nu_{\mu}}+Y_{\Delta\nu_{\tau}}+
Y_{\Delta e}-\frac{1}{2}Y_{\Delta n},\label{eq:Y_below_muon_mass}
\end{eqnarray}
where $Y_{\Delta i}\equiv\left(n_{i}-n_{\bar{i}}\right)/s$. Assuming
the baryon $Y_{B}$ and lepton $Y_{L}$ asymmetries are frozen after
electroweak sphaleron processes freeze out, we have\footnote{We use the relation $Y_B = c (Y_B - Y_L)$ where $c = 0.315$~\cite{Babu:2024ahk} and this gives $d = c/(1-c)$.}
\begin{eqnarray}
Y_{B} & = & -dY_{L},
\end{eqnarray}
where $d=0.460$. At temperatures below the muon mass, we have
just neutrons, protons, neutrinos and electrons, hence
\begin{eqnarray}
Y_{B} & = & Y_{\Delta n}+Y_{\Delta p},\quad Y_{L}=Y_{\Delta\nu_{e}}+Y_{\Delta\nu_{\mu}}+Y_{\Delta\nu_{\tau}}+Y_{\Delta e}.
\end{eqnarray}

\begin{figure}
\begin{centering}
\includegraphics[scale=0.8]{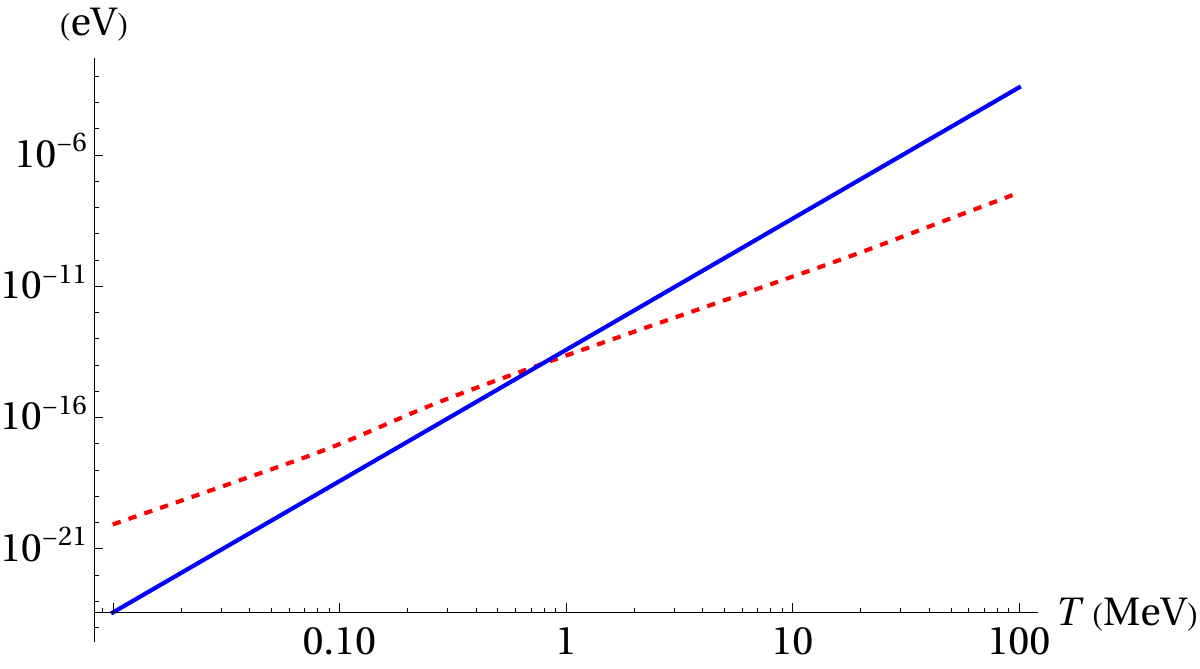}
\par\end{centering}
\caption{The absolute value of CP-asymmetry contribution in eq.~\eqref{eq:CP_matter_potential} (red dashed curve) and of the finite-temperature contribution to the matter potential in Eq.~\eqref{eq:matter_potential} (blue solid curve).\protect\label{fig:matter_potential}
}

\end{figure}

For an illustrative estimate, we assume weak equilibrium at temperatures
$T \gg m_n - m_p$ and flavor equilibration among neutrinos through
oscillations, such that
\begin{eqnarray}
Y_{\Delta n} & \simeq & Y_{\Delta p},\quad Y_{\Delta\nu_{e}}\simeq Y_{\Delta\nu_{\mu}}\simeq Y_{\Delta\nu_{\tau}}\equiv Y_{\Delta\nu}.
\end{eqnarray}
Relaxing the first assumption down to weak freeze-out changes the result below by less than 2\%.
Together with charge neutrality, $Y_{\Delta p}=Y_{\Delta e}$, we obtain
\begin{eqnarray}
-3dY_{\Delta\nu}=Y_B\left(1+\frac{d}{2}\right),
\end{eqnarray}
and eq. (\ref{eq:Y_below_muon_mass}) gives
\begin{eqnarray}
Y & = & 
-\left(\frac{5}{12} + \frac{4}{3d}\right)Y_{B}.
\end{eqnarray}
Using $Y_{B}=8.7\times10^{-11}$, we
obtain $Y= -2.9\times10^{-10}$. Considering neutrino energy to be
equal to its average energy in thermal equilibrium, $E\sim\left\langle E\right\rangle =3.15T$,
we plot in Fig.~\ref{fig:matter_potential} the absolute value of eq.~\eqref{eq:CP_matter_potential} (red dashed
curve) and eq.~\eqref{eq:matter_potential} (blue solid curve).
We see that the CP-asymmetry contribution becomes relevant for 
$T\lesssim 0.8$~MeV. This effect could influence active--sterile conversion for $|\delta m_j^2| \lesssim 10^{-8}\,{\rm eV}^2$, depending on the assumed primordial lepton asymmetry. We will leave the study of smaller mass splitting and of having large lepton asymmetry~\cite{Foot:1995bm} for the future.

\bibliography{main}% Produces the bibliography via BibTeX.

\end{document}